\documentclass[11pt]{article}
\usepackage[utf8]{inputenc}
\usepackage[T1]{fontenc}
\usepackage{mathptmx}
\usepackage[letterpaper,margin=1in,headheight=14pt]{geometry}
\usepackage{amsmath}
\usepackage{graphicx}
\usepackage{longtable,booktabs,array,calc}
\usepackage{pdflscape}
\usepackage{needspace}
\usepackage[font=small,labelformat=empty]{caption}
\usepackage{textcomp}
\usepackage[numbers,super,sort&compress]{natbib}
\usepackage{xcolor}
\usepackage[hidelinks,pdfusetitle,unicode]{hyperref}
\usepackage{url}
\usepackage{fancyhdr}
\usepackage{microtype}

\fancypagestyle{plain}{\fancyhf{}\fancyhead[R]{\small\scshape A preprint}\fancyfoot[C]{\thepage}}

\hypersetup{pdftitle={Thermodynamic Screening of Pharmaceutical Routes for Strongly Exothermic Steps Using Machine Learning},
  pdfauthor={Navin Rajapriya, Kotaro Kawajiri}}

\begin{document}
\thispagestyle{plain}
\begin{center}
\rule{\linewidth}{1.5pt}\\[0.6em]
{\LARGE\bfseries Thermodynamic Screening of Pharmaceutical Routes for Strongly Exothermic Steps Using Machine Learning\par}
\vspace{0.4em}\rule{\linewidth}{0.5pt}\\[1.2em]
{\large Navin Rajapriya\textsuperscript{*} \quad Kotaro Kawajiri}\\[0.6em]
AIZOTH Inc., 2nd Floor, Daiwa Roynet Hotel Tsukuba Bldg, 1-5-7 Azuma, Tsukuba, Ibaraki 305-0031, Japan\\[0.4em]
{\small \textsuperscript{*}Corresponding author: \href{mailto:navin.rajapriya@aizoth.com}{navin.rajapriya@aizoth.com}; ORCID: \href{https://orcid.org/0000-0001-5318-5983}{0000-0001-5318-5983}}\\[0.8em]
{\small December 17, 2026}
\end{center}
\vspace{0.5em}
\begin{abstract}
Early process development requires thermochemical comparisons before measurements are available for many candidate species. We combine machine-learned molecular properties with tabulated values to estimate gas-phase reaction enthalpies and solvent vaporization energies, propagating uncertainties estimated from held-out prediction errors to assess which comparisons are resolved. Across 43 reactions with NIST-derived reference enthalpies, the screen resolved 22 reaction signs, all correctly, including 16 of 17 strongly exothermic reactions. Approximate 95\% prediction intervals contained 41 reference values. Pharmaceutical examples resolve 4 of 15 nitroarene-reduction comparisons and 13 of 28 solvent vaporization-energy comparisons, while leaving a comparison between two synthetic routes unresolved. The results establish the screening resolution within the tested set and show how uncertainty constrains interpretation of candidate reactions and solvents before synthesis. Gas-phase enthalpies and reference-temperature vaporization energies provide preliminary inputs to process assessment; they do not establish operating hazards or total solvent-recovery demand.

\noindent\textbf{Keywords:} machine learning, thermophysical properties, reaction enthalpy, uncertainty propagation, route scouting, solvent vaporization energy
\end{abstract}

\section*{1. Introduction}\label{introduction}

Early process development involves comparing candidate reactions and solvents before thermochemical measurements are available for many of them. Reaction enthalpies describe the energy released or absorbed by a transformation, while vaporization enthalpies provide one contribution to solvent-recovery demand. Estimates of these quantities can inform preliminary assessment while alternatives remain open, particularly in pharmaceutical route scouting, where proposed intermediates may lack measured properties\cite{r1,r2,r3}.

The usefulness of an estimate depends on whether its uncertainty is small enough to resolve the question being asked. A reaction enthalpy may be sufficiently far from zero to establish an exothermic sign, yet two candidate reactions may differ by too little to support a ranking. Likewise, a difference in solvent vaporization energy must be interpreted against prediction uncertainty before it can support an energetic comparison. Early screening therefore requires both property estimates and an assessment of their resolution.

Several methods provide thermochemical information. Reaction calorimetry measures the heat released by a reacting system, while differential scanning calorimetry screens thermal instability; both require physical material\cite{r4,r5}. Group-contribution methods provide rapid property estimates\cite{r6}, and quantum-chemical methods have been applied to reaction energetics and process-safety assessment\cite{r3,r7}. Machine learning offers structure-based thermochemical predictions\cite{r8}; for example, Dabros et al. predicted measured reaction enthalpies and classified thermal criticality within one reaction family\cite{r5}. Previous work has also propagated thermochemical uncertainty into reaction properties and kinetic predictions\cite{r9,r10}. These approaches motivate evaluating the resolution of derived screening quantities alongside molecular prediction accuracy.

Here, we ask which thermodynamic comparisons can be resolved by combining machine-learned molecular properties with tabulated values for selected small molecules. We estimate standard gas-phase reaction enthalpies at 298.15 K and solvent vaporization energies per kilogram at 298 K, and propagate uncertainties estimated from held-out prediction errors to each result (Figure 1). We hypothesize that these uncertainty estimates allow the screen to resolve the sign of most strongly exothermic reactions in the benchmark, while leaving smaller enthalpies unresolved.

We assess reaction-sign agreement and interval coverage against 43 reactions with NIST-derived reference enthalpies. Three pharmaceutical examples then examine the interpretation of nitroarene-reduction estimates, solvent vaporization-energy differences, and two routes to a piperidine building block. Together, the benchmark and examples establish the resolution observed in the tested set and illustrate where the estimates can inform preliminary assessment or remain insufficient to support a comparison.

\begin{figure}[htbp]
\centering
\includegraphics[width=\linewidth]{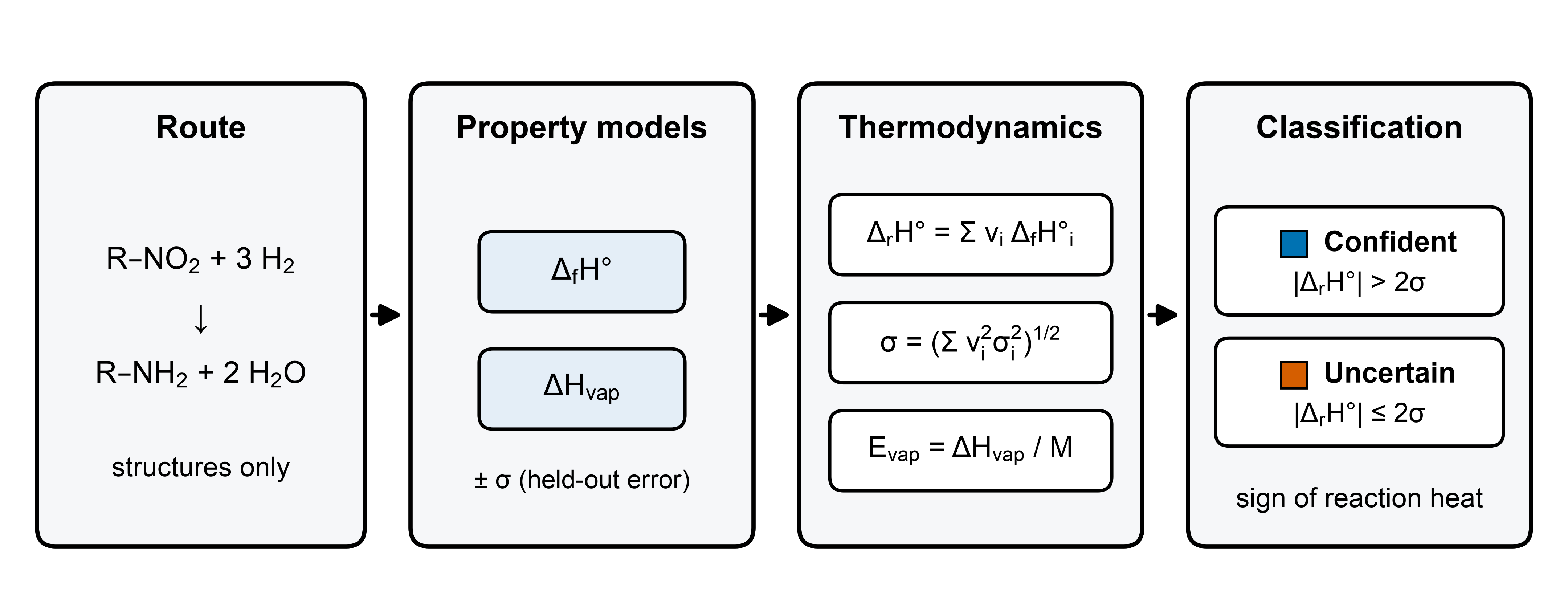}
\caption{\textbf{Figure 1.} Thermodynamic screening before synthesis. Predicted molecular properties and tabulated values for selected small molecules are combined through thermodynamic relations to estimate reaction enthalpies and solvent vaporization energies. Propagated prediction errors determine whether a reaction sign is resolved (labeled confident in the diagram) or unresolved (uncertain).}
\end{figure}

\section*{2. Methods}\label{methods}

\subsection*{2.1 Data and Prediction Models}\label{data-and-prediction-models}

The screening calculations use two molecular properties: standard gas-phase enthalpy of formation and enthalpy of vaporization. We obtained data for both from property tables distributed with the chemicals library\cite{r11}. The formation-enthalpy data contain 4,827 entries at 298.15 K and 1 bar from the Yaws compilation, whose source documentation describes the values as mostly estimated\cite{r12}. The vaporization-enthalpy data contain 2,498 entries at 298 K from the reference compilation of Gharagheizi et al.\cite{r13}. The additional property models, which are not used in the screening calculations, are described in the Supporting Information\cite{r14,r15,r16}.

We represented each molecule using 2,276 features computed with RDKit\cite{r17}: 217 two-dimensional descriptors, 11 three-dimensional shape descriptors from an ETKDG conformer\cite{r18}, and a 2,048-bit Morgan fingerprint of radius 2\cite{r19}. Features were calculated from structures with explicit hydrogen atoms. The formation- and vaporization-enthalpy models use gradient-boosted trees (XGBoost\cite{r20}). Preprocessing and cross-validation used scikit-learn\cite{r21}. Hyperparameters were fixed without tuning. Model selection within each training fold is described below; candidate models and settings are detailed in the Supporting Information. Models trained on all available data are deployed in Multi-Sigma-Alchemy (AIZOTH Inc.)\cite{r22} and supplied predictions for case-study species absent from the training data.

\subsection*{2.2 Model Evaluation and Uncertainty}\label{model-evaluation-and-uncertainty}

We evaluated prediction accuracy using grouped 10-fold cross-validation. Entries with the same molecular identity or identical feature vectors were kept together, so that no structure appeared in both training and test data. Within each training fold, we compared candidate models on a separate grouped validation split (15\%) and selected the one with the lowest root-mean-square error (RMSE). We then refitted that model on the full training fold and predicted the test fold. Imputation and any target transformation were fitted only to the corresponding training data. We report mean absolute error (MAE), RMSE and R\ensuremath{^{2}} as the mean \ensuremath{\pm} standard deviation across test folds. These results evaluate the modeling procedure; the deployed models were trained on all available data after their model types had been selected earlier using a single validation split.

We estimated uncertainty from the pooled errors of out-of-fold predictions for neutral organic molecules containing only C, H, N, O, F, Cl, S and Br, matching the chemistry of the case studies. The RMSE was 30.5 kJ/mol for enthalpy of formation and 4.8 kJ/mol for enthalpy of vaporization. We used these values as shared uncertainty scales (\ensuremath{\sigma}), rather than estimates specific to each molecule. This approximation assumes that errors are unbiased, approximately normally distributed and similar in magnitude across molecules. We used the reaction benchmark to assess the coverage of the resulting intervals. Results for both this organic-subset uncertainty and the uncertainty calculated from all data were available when we chose the scale; the comparison is reported in the Supporting Information. Quoted uncertainties are \ensuremath{\pm}1\ensuremath{\sigma}, while error bars show \ensuremath{\pm}2\ensuremath{\sigma}, interpreted as approximate 95\% prediction intervals under these assumptions.

\subsection*{2.3 Reaction Enthalpies and Uncertainty Propagation}\label{reaction-enthalpies-and-uncertainty-propagation}

We calculated standard reaction enthalpies from formation enthalpies using Hess's law:

\begin{equation*}\Delta_{\mathrm{r}}H^{\circ} = \sum_i \nu_i\,\Delta_{\mathrm{f}}H^{\circ}_i \tag{1}\end{equation*}

Here, \ensuremath{\Delta}fH\ensuremath{^{\circ}}\ensuremath{_{i}} is the standard formation enthalpy of species i, and \ensuremath{\nu}\ensuremath{_{i}} is its stoichiometric coefficient, positive for products and negative for reactants. We used tabulated formation enthalpies\cite{r23} for H\ensuremath{_{2}}, H\ensuremath{_{2}}O, CO\ensuremath{_{2}}, N\ensuremath{_{2}}, O\ensuremath{_{2}}, NH\ensuremath{_{3}}, HCl, CO, Cl\ensuremath{_{2}}, HNO\ensuremath{_{3}} and CH\ensuremath{_{4}}, and model predictions for the remaining species. We neglected uncertainties in the tabulated values relative to the model error scale.

Assuming independent prediction errors, we calculated the uncertainty in each reaction enthalpy as

\begin{equation*}\sigma(\Delta_{\mathrm{r}}H^{\circ}) = \Bigl(\sum_i \nu_i^{2}\,\sigma_i^{2}\Bigr)^{1/2} \tag{2}\end{equation*}

where \ensuremath{\sigma}\ensuremath{_{i}} is the uncertainty assigned to species i, and the sum includes only species with predicted formation enthalpies. Correlated errors between chemically similar species could make this estimate too large or too small. We classified a reaction sign as resolved when its approximate 95\% prediction interval excluded zero, \textbar \ensuremath{\Delta}rH\ensuremath{^{\circ}}\textbar{} \textgreater{} 2\ensuremath{\sigma}(\ensuremath{\Delta}rH\ensuremath{^{\circ}}), and as unresolved otherwise. This classification concerns the sign of the reaction enthalpy. No experiments were performed in this study, and steps identified as strongly exothermic require calorimetric hazard assessment before scale-up.

\subsection*{2.4 Benchmark Reactions}\label{benchmark-reactions}

We evaluated the screen against 43 gas-phase reactions, each containing at least one species whose formation enthalpy was predicted. Reference reaction enthalpies were calculated from NIST WebBook formation enthalpies\cite{r24}. Using these reference values, we grouped reactions as strongly exothermic (\ensuremath{\Delta}rH\ensuremath{^{\circ}} \ensuremath{\leq} \ensuremath{-}100 kJ/mol), near-thermoneutral (\textbar \ensuremath{\Delta}rH\ensuremath{^{\circ}}\textbar{} \textless{} 30 kJ/mol), or moderate (the remainder). Of the 50 species requiring predictions, 49 were represented in the training data, so we used their grouped out-of-fold predictions. For trans-2-butene, which was absent from the training data, we used the model trained on all available data. The benchmark therefore compares predictions with NIST-derived reaction enthalpies rather than with the training values. Shared species link 32 of the 43 reactions, so the outcomes are not statistically independent. Table S2 lists the reactions and results.

\subsection*{2.5 Case Studies}\label{case-studies}

We calculated solvent vaporization energy as \ensuremath{\Delta}Hvap (298 K)/M, where M is the molar mass, and expressed it in MJ/kg. This quantity represents the latent heat needed to vaporize a solvent at the reference temperature. It excludes sensible heat and other process-specific contributions to solvent recovery. We considered a difference between two solvents resolved when its absolute value exceeded twice the combined uncertainty, calculated assuming independent prediction errors.

We applied the screen to six nitroarene-to-aniline reductions, eight process solvents, and two routes to the piperidine building block 1-benzylpiperidin-4-ol. The solvents were N,N-dimethylformamide (DMF), N-methyl-2-pyrrolidone (NMP), \ensuremath{\gamma}-valerolactone (GVL), dihydrolevoglucosenone (Cyrene), ethyl acetate (EtOAc), 2-methyltetrahydrofuran (2-MeTHF), cyclopentyl methyl ether (CPME) and dichloromethane. The two routes used either reductive amination of piperidin-4-ol with benzaldehyde and hydrogen or alkylation with benzyl chloride. For species present in the training data, we used grouped out-of-fold predictions. For those absent from it, we used models trained on all available data. Table S3 lists the case-study predictions and pairwise comparisons.

\section*{3. Results and Discussion}\label{results-and-discussion}

\subsection*{3.1 Accuracy of Structure-Based Property Predictions}\label{accuracy-of-structure-based-property-predictions}

XGBoost was selected in all ten cross-validation folds for both properties. In grouped cross-validation, the models predicted enthalpies of formation and vaporization with R\ensuremath{^{2}} values of 0.955 \ensuremath{\pm} 0.027 and 0.968 \ensuremath{\pm} 0.014, respectively (Table 1, Figure 2). For reaction screening, the absolute error in formation enthalpy matters because it determines how small a reaction enthalpy the screen can resolve. Across all 4,827 entries, RMSE was 59 \ensuremath{\pm} 19 kJ/mol, driven largely by a small number of inorganic and organometallic species. For the 4,190 neutral organic molecules within the defined chemical domain, pooled RMSE was 30.5 kJ/mol, the uncertainty scale used in the screening calculations. For vaporization enthalpy, MAE was 2.5 kJ/mol. Because the formation-enthalpy compilation contains mostly estimated values, these cross-validation results measure agreement with that compilation. Table 1 also lists the other property models; their parity plots are in the Supporting Information.

\begin{figure}[htbp]
\centering
\includegraphics[width=4.95in]{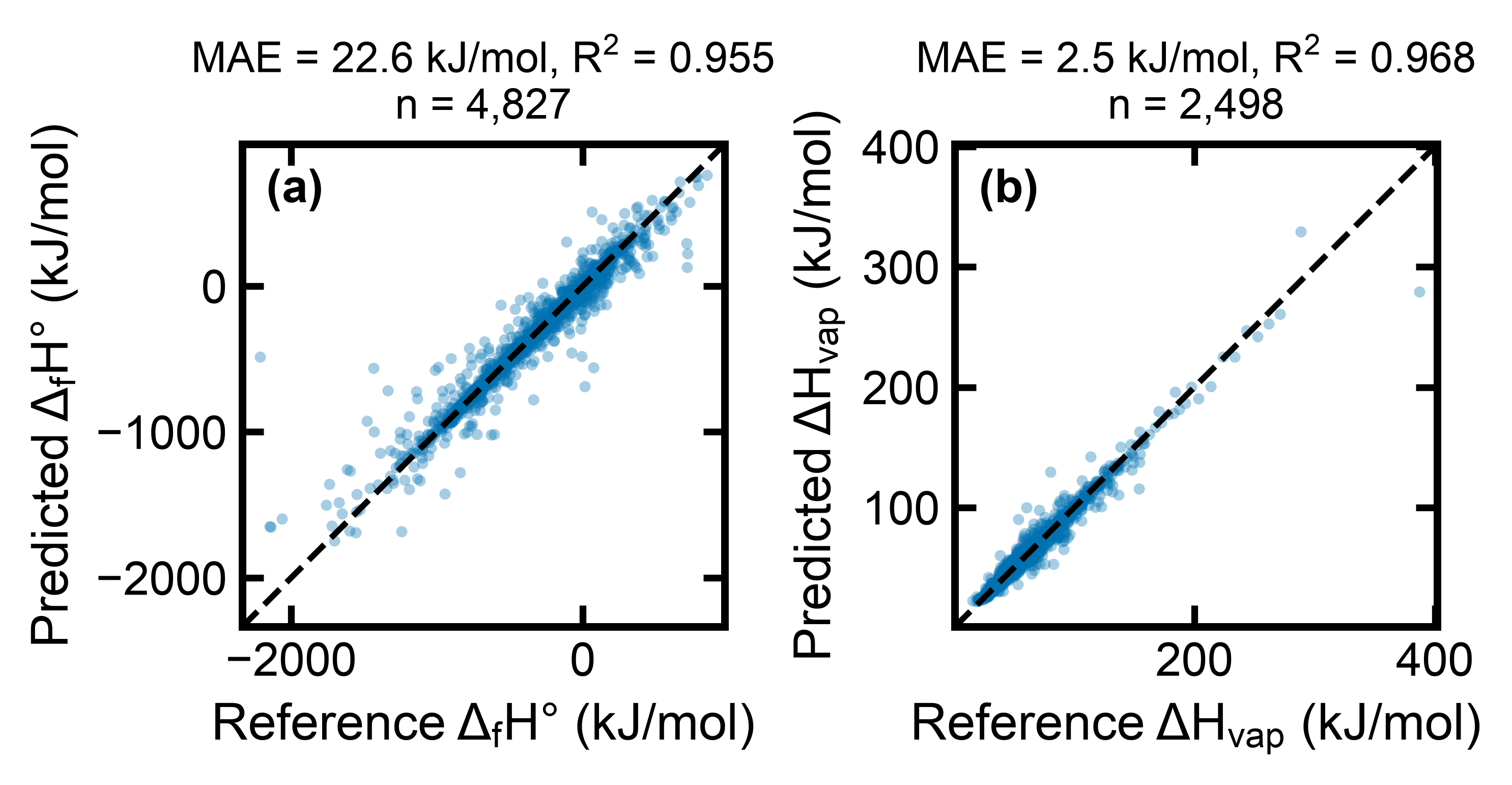}
\caption{\textbf{Figure 2.} Out-of-fold predicted versus reference values from grouped cross-validation for (a) the standard enthalpy of formation of the ideal gas at 298.15 K and (b) the enthalpy of vaporization at 298 K. Dashed lines denote parity.}
\end{figure}

\needspace{8\baselineskip}\textbf{Table 1.} Grouped cross-validation performance of all property models (mean \ensuremath{\pm} SD over 10 folds). Only \ensuremath{\Delta}fH\ensuremath{^{\circ}} and \ensuremath{\Delta}Hvap are used in the screening calculations. The last column gives the pooled RMSE on neutral organic molecules, used as \ensuremath{\sigma}.

{\def\LTcaptype{none} 
\begin{longtable}[]{@{}
  >{\raggedright\arraybackslash}p{(\linewidth - 12\tabcolsep) * \real{0.2153}}
  >{\raggedright\arraybackslash}p{(\linewidth - 12\tabcolsep) * \real{0.1139}}
  >{\raggedleft\arraybackslash}p{(\linewidth - 12\tabcolsep) * \real{0.1015}}
  >{\raggedright\arraybackslash}p{(\linewidth - 12\tabcolsep) * \real{0.1328}}
  >{\raggedright\arraybackslash}p{(\linewidth - 12\tabcolsep) * \real{0.1421}}
  >{\raggedright\arraybackslash}p{(\linewidth - 12\tabcolsep) * \real{0.1597}}
  >{\raggedright\arraybackslash}p{(\linewidth - 12\tabcolsep) * \real{0.1347}}@{}}
\toprule\noalign{}
\begin{minipage}[b]{\linewidth}\raggedright
\textbf{Property}
\end{minipage} & \begin{minipage}[b]{\linewidth}\raggedright
\textbf{Unit}
\end{minipage} & \begin{minipage}[b]{\linewidth}\raggedleft
\textbf{n}
\end{minipage} & \begin{minipage}[b]{\linewidth}\raggedright
\textbf{MAE}
\end{minipage} & \begin{minipage}[b]{\linewidth}\raggedright
\textbf{RMSE}
\end{minipage} & \begin{minipage}[b]{\linewidth}\raggedright
\textbf{R\ensuremath{^{2}}}
\end{minipage} & \begin{minipage}[b]{\linewidth}\raggedright
\textbf{RMSE, organic subset}
\end{minipage} \\
\midrule\noalign{}
\endhead
\bottomrule\noalign{}
\endlastfoot
\ensuremath{\Delta}fH\ensuremath{^{\circ}} (g, 298.15 K) & kJ/mol & 4,827 & 22.6 \ensuremath{\pm} 3.6 & 59.3 \ensuremath{\pm} 19.1 & 0.955 \ensuremath{\pm} 0.027 & 30.5 \\
\ensuremath{\Delta}Hvap (298 K) & kJ/mol & 2,498 & 2.5 \ensuremath{\pm} 0.3 & 4.7 \ensuremath{\pm} 1.5 & 0.968 \ensuremath{\pm} 0.014 & 4.8 \\
\midrule
S\ensuremath{^{\circ}} (g, 298.15 K) & J/(mol K) & 4,827 & 11.4 \ensuremath{\pm} 1.6 & 30.2 \ensuremath{\pm} 10.6 & 0.988 \ensuremath{\pm} 0.009 & -- \\
\ensuremath{\Delta}Hsub (298 K) & kJ/mol & 1,142 & 7.3 \ensuremath{\pm} 0.9 & 10.7 \ensuremath{\pm} 1.7 & 0.819 \ensuremath{\pm} 0.045 & -- \\
\ensuremath{\Delta}Hfus (Tm) & kJ/mol & 1,012 & 8.0 \ensuremath{\pm} 0.9 & 13.8 \ensuremath{\pm} 2.7 & 0.710 \ensuremath{\pm} 0.108 & -- \\
Tb & K & 12,156 & 25.1 \ensuremath{\pm} 0.8 & 42.2 \ensuremath{\pm} 1.8 & 0.726 \ensuremath{\pm} 0.029 & -- \\
Tm & K & 9,536 & 26.0 \ensuremath{\pm} 0.6 & 36.7 \ensuremath{\pm} 1.6 & 0.818 \ensuremath{\pm} 0.020 & -- \\
\end{longtable}
}

\subsection*{3.2 Reaction Energetics and Sign Resolution}\label{reaction-energetics-and-sign-resolution}

Across the 43 benchmark reactions, the median absolute difference between predicted and NIST-derived reaction enthalpies was 25 kJ/mol (Figure 3). The screen resolved the sign of 22 reactions, all correctly, and left the remaining 21 signs unresolved (Table 2). It resolved 16 of the 17 strongly exothermic reactions, including nitrobenzene reduction, for which the predicted enthalpy was \ensuremath{-}409 \ensuremath{\pm} 43 kJ/mol compared with the NIST-derived value of \ensuremath{-}465 kJ/mol. None of the 11 near-thermoneutral reaction signs was resolved, consistent with the screen's limited resolution for small reaction enthalpies. The approximate 95\% prediction intervals contained 41 of the 43 reference values. The benchmark contains small molecules, and 32 of the 43 reactions share predicted species; these outcomes therefore do not establish independent-test performance or generalization to larger pharmaceutical intermediates.

\begin{figure}[htbp]
\centering
\includegraphics[width=4.48in]{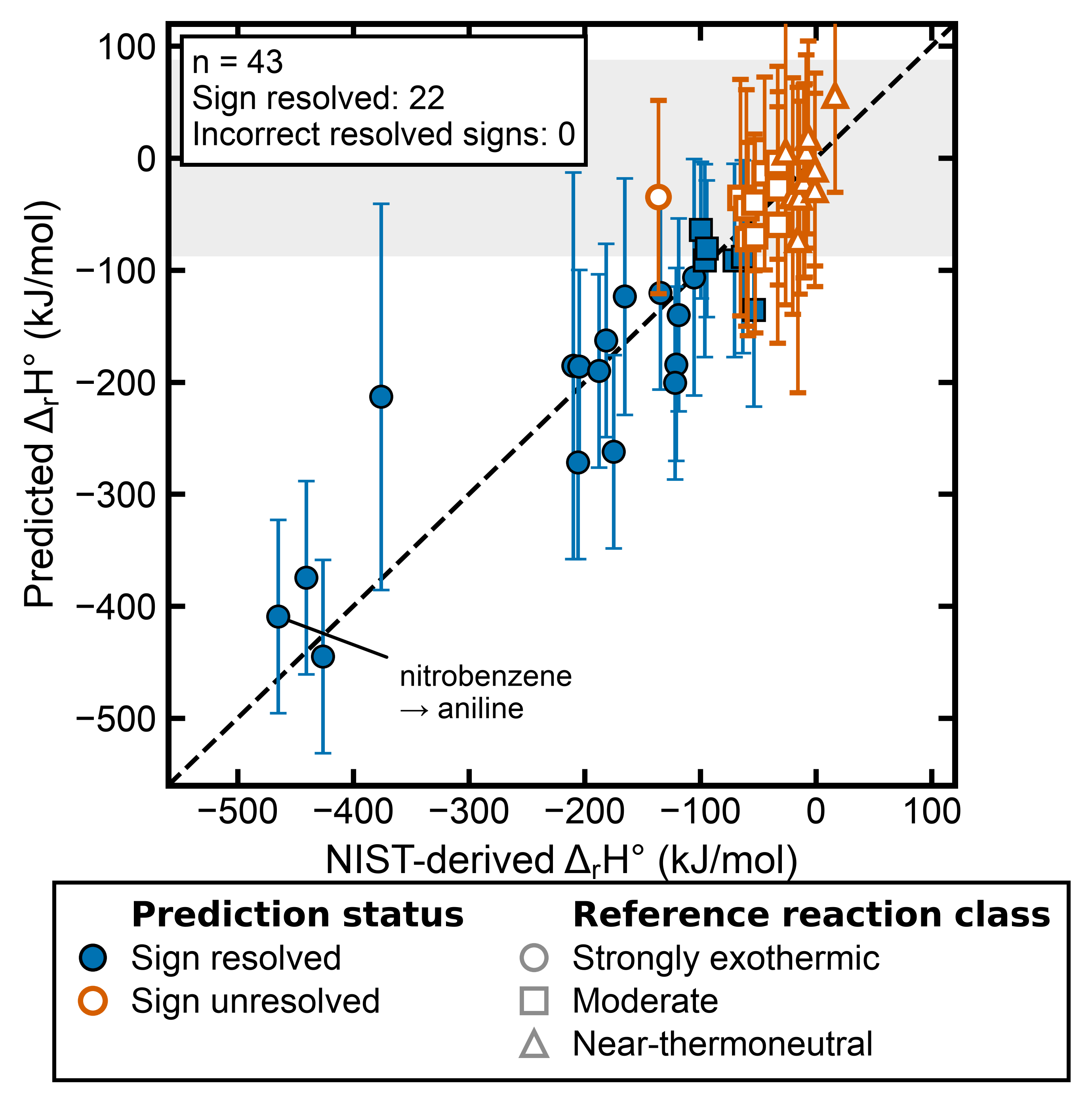}
\caption{\textbf{Figure 3.} Predicted versus NIST-derived standard reaction enthalpies for 43 gas-phase reactions. Marker fill shows whether the screen resolved the sign of the reaction enthalpy (filled, blue) or not (open, orange); marker shape shows the reaction class assigned from the NIST-derived value. Error bars span \ensuremath{\pm}2\ensuremath{\sigma}, the approximate 95\% prediction interval obtained by propagating the per-species uncertainty (\ensuremath{\sigma} = 30.5 kJ/mol) through the Hess-law sum. The grey band spans \ensuremath{\pm}2\ensuremath{\sigma}\ensuremath{\surd}2 = \ensuremath{\pm}86 kJ/mol, the interval within which a reaction with two predicted species cannot have its sign resolved; reactions with more or fewer predicted species have a correspondingly wider or narrower threshold, so the band is not a universal boundary. No reaction was assigned a resolved sign that disagreed with the reference value.}
\end{figure}

\needspace{8\baselineskip}\textbf{Table 2. Sign resolution for 43 benchmark reactions (\ensuremath{\sigma} = 30.5 kJ/mol per predicted species; grouped out-of-fold predictions)}

{\def\LTcaptype{none} 
\begin{longtable}[]{@{}
  >{\raggedright\arraybackslash}p{(\linewidth - 10\tabcolsep) * \real{0.2744}}
  >{\raggedleft\arraybackslash}p{(\linewidth - 10\tabcolsep) * \real{0.0646}}
  >{\raggedleft\arraybackslash}p{(\linewidth - 10\tabcolsep) * \real{0.1754}}
  >{\raggedleft\arraybackslash}p{(\linewidth - 10\tabcolsep) * \real{0.1619}}
  >{\raggedleft\arraybackslash}p{(\linewidth - 10\tabcolsep) * \real{0.1754}}
  >{\raggedleft\arraybackslash}p{(\linewidth - 10\tabcolsep) * \real{0.1483}}@{}}
\toprule\noalign{}
\begin{minipage}[b]{\linewidth}\raggedright
\textbf{Reaction class (kJ/mol)}
\end{minipage} & \begin{minipage}[b]{\linewidth}\raggedleft
\textbf{n}
\end{minipage} & \begin{minipage}[b]{\linewidth}\raggedleft
\textbf{Resolved, correct sign}
\end{minipage} & \begin{minipage}[b]{\linewidth}\raggedleft
\textbf{Unresolved}
\end{minipage} & \begin{minipage}[b]{\linewidth}\raggedleft
\textbf{Resolved, wrong sign}
\end{minipage} & \begin{minipage}[b]{\linewidth}\raggedleft
\textbf{Median abs. error (kJ/mol)}
\end{minipage} \\
\midrule\noalign{}
\endhead
\bottomrule\noalign{}
\endlastfoot
Strongly exothermic (\ensuremath{\Delta}rH\ensuremath{^{\circ}} \ensuremath{\leq} \ensuremath{-}100) & 17 & 16 & 1 & 0 & 42.1 \\
Moderate & 15 & 6 & 9 & 0 & 20.8 \\
Near-thermoneutral (\ensuremath{-}30 to +30) & 11 & 0 & 11 & 0 & 20.7 \\
All & 43 & 22 & 21 & 0 & 24.6 \\
\end{longtable}
}

\subsection*{3.3 Case Studies in Pharmaceutical Process Development}\label{case-studies-in-pharmaceutical-process-development}

\textbf{Reaction energetics of nitroarene reductions.} Reducing nitroarenes to anilines is a common and highly exothermic step in pharmaceutical synthesis\cite{r25,r26}. We screened nitrobenzene and five substituted nitroarenes and nitropyridines used as pharmaceutical intermediates (Figure 4a). All six reductions were predicted to release 400--570 kJ/mol, equivalent to 2,600--4,400 kJ per kilogram of product, and all had resolved exothermic signs. Four of the 15 pairwise differences exceed twice their propagated uncertainty under the independent-error assumption (Table S3d), although the estimates do not support a complete ranking of heat release. Nitrobenzene, 4-chloronitrobenzene and their corresponding anilines were held out during training. The other four substrates were absent from the training data and were evaluated using the deployed model. Among the sources consulted, only nitrobenzene had a NIST-derived gas-phase reaction enthalpy (\ensuremath{-}465 kJ/mol). For the other reductions, the screen provides estimates where reference data are missing. These estimates provide an initial scale of gas-phase heat release for the candidate reductions; their applicability to experimental heat release requires assessment of phase and solution effects.

\textbf{Solvent vaporization energy.} Predicted solvent vaporization energies ranged from 0.35 MJ/kg for dichloromethane and CPME to 0.62 MJ/kg for DMF (Figure 4b). Six solvents had held-out predictions; CPME and Cyrene were absent from the training data and were evaluated using the deployed model. Thirteen of the 28 pairwise differences are resolved under the independent-error assumption (Table S3e). Under the stated uncertainty, the screen distinguished three solvents with higher vaporization energies (DMF, NMP and GVL) from four with lower values (dichloromethane, 2-MeTHF, ethyl acetate and CPME). The GVL--ethyl acetate difference was close to the resolution threshold, and differences within either group remained unresolved. In particular, DMF and GVL differed by 0.06 MJ/kg, less than twice their combined uncertainty of 0.16 MJ/kg. The screen therefore does not establish an energy saving from replacing DMF with GVL. Cyrene had a predicted value of 0.48 MJ/kg, distinguishable only from CPME under the same criterion. Table S4 lists compiled reference values with their sources, temperatures and verification status. Solvent loading, sensible heat, recovery conditions, and process performance are needed to assess the effect of these differences on a specific process.

\textbf{Route choice.} Both routes to 1-benzylpiperidin-4-ol had resolved exothermic signs for the reactions as written (Figure 4c). The predicted enthalpy was \ensuremath{-}173 \ensuremath{\pm} 53 kJ/mol for reductive amination with benzaldehyde and hydrogen, and \ensuremath{-}143 \ensuremath{\pm} 53 kJ/mol for alkylation with benzyl chloride. The difference between the routes was 29 kJ/mol, below twice its uncertainty of 86 kJ/mol after accounting for the cancellation of shared species. Both reaction signs are resolved, but their difference is not; the predicted enthalpies therefore provide no basis for preferring either route on heat release.

\begin{figure}[htbp]
\centering
\includegraphics[width=\linewidth]{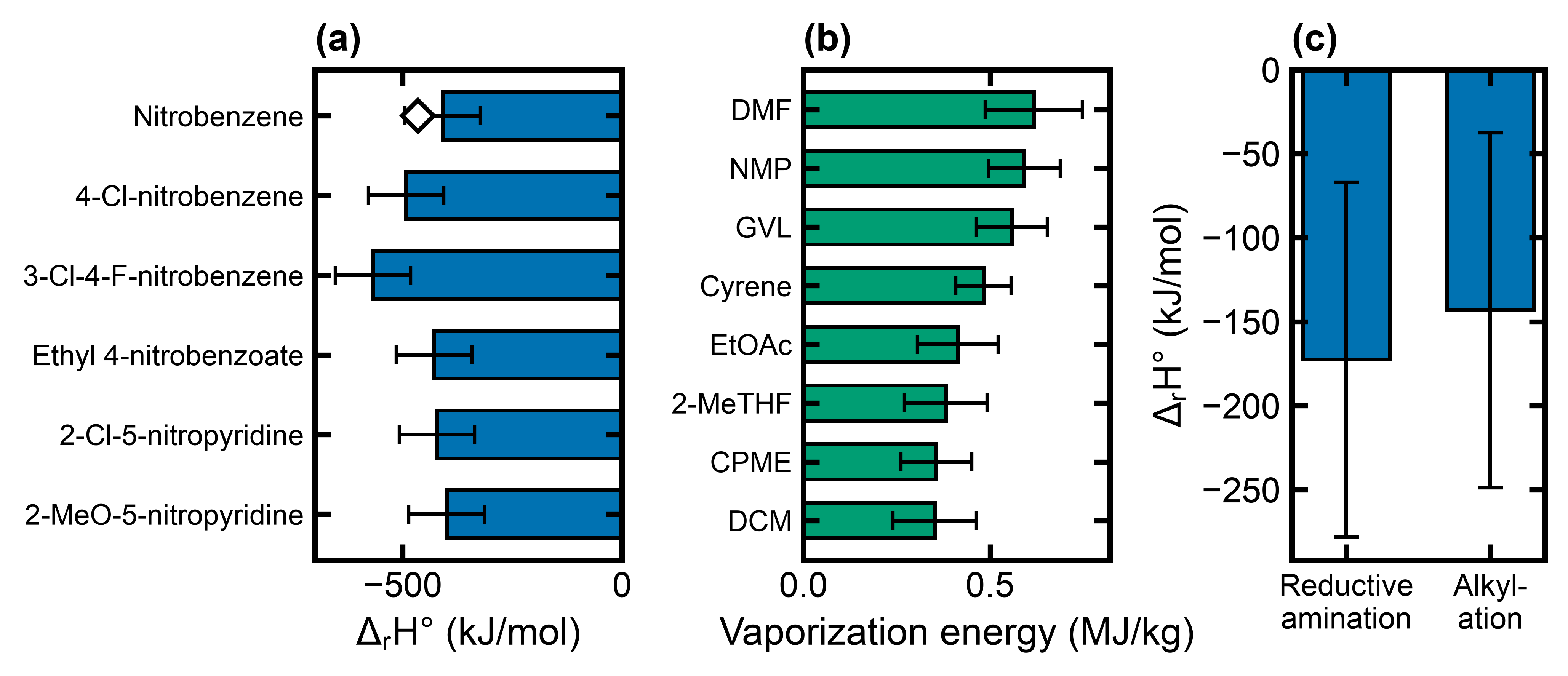}
\caption{\textbf{Figure 4.} Route-scouting examples. (a) Predicted reaction enthalpies for six nitroarene reductions; the diamond marks the NIST-derived value for nitrobenzene, the only one of the six for which the sources consulted provided an accepted gas-phase reference value. (b) Predicted vaporization energy (\ensuremath{\Delta}Hvap/M at 298 K) of eight process solvents. (c) Predicted reaction enthalpies of two routes to 1-benzylpiperidin-4-ol. Error bars: approximate 95\% prediction interval (\ensuremath{\pm}2\ensuremath{\sigma}). Held-out predictions are used for species in the training data.}
\end{figure}

\subsection*{3.4 Implications for Early-Stage Route Assessment}\label{implications-for-early-stage-route-assessment}

The benchmark and examples distinguish two uses of a thermodynamic screen: establishing a reaction's exothermic or endothermic sign and comparing the magnitudes of candidate quantities. The screen resolved 16 of 17 strongly exothermic benchmark reactions, whereas the two piperidine routes illustrate that resolved signs do not imply a resolved difference between routes. The solvent comparison similarly distinguishes differences that exceed the propagated uncertainty from those that remain unresolved. These results provide a quantitative basis for interpreting preliminary estimates before synthesis. They could help frame subsequent measurements, although changes in experimental decisions were not tested. Application to process conditions requires consideration of reaction kinetics, phase changes, solution effects, and solvent-recovery conditions beyond the quantities evaluated here.

\section*{4. Conclusions}\label{conclusions}

Combining machine-learned formation and vaporization enthalpies with tabulated values and propagated prediction errors provides thermodynamic estimates with explicit screening resolution. Against 43 gas-phase reactions with NIST-derived enthalpies, the median absolute error was 25 kJ/mol. The screen resolved 22 reaction signs, all correctly, including 16 of 17 strongly exothermic reference reactions; approximate 95\% prediction intervals contained 41 reference values. These results support the hypothesis within the tested set, whose reactions include shared species.

The pharmaceutical examples show how that resolution constrains interpretation before synthesis. The screen estimates strongly exothermic nitroarene reductions and distinguishes some solvent vaporization-energy differences, while leaving the piperidine-route comparison and the DMF--GVL difference unresolved. Thus, the same calculation can supply preliminary energetic information and indicate when its precision is insufficient to support a preference.

The demonstrated contribution is the evaluation of thermodynamic screening resolution for these reactions and solvents. The estimates could inform subsequent experimental assessment, but gas-phase energetics and reference-temperature vaporization energies require additional process information before they can support conclusions about operating safety, recovery energy, or sustainability.

\section*{Supporting Information}\label{supporting-information}

Final data-set sizes, evaluation settings and grouped cross-validation results for the thermophysical property models (Tables S1 and S1b); benchmark reactions, predictions, uncertainties, sign classifications, exclusions and shared species (Tables S2 and S2b); case-study predictions, pairwise comparisons and species-level inputs (Tables S3a--S3f); compiled solvent vaporization-enthalpy references and verification status (Table S4); parity plots for the remaining thermophysical property models (Figures S1--S5). The Supporting Information is appended after the references.

\section*{Data Availability Statement}\label{data-availability-statement}

The source data sets used for model training are publicly available from the cited compilations\cite{r12,r13,r14,r15,r16}. Predictions for the benchmark reactions and the case studies, and the evaluation settings, are provided in the Supporting Information; out-of-fold predictions for the full training sets are available from the corresponding author on reasonable request. The trained models were developed and are deployed in Multi-Sigma-Alchemy (AIZOTH Inc.), proprietary software; information on access is available from the product page\cite{r22}.

\section*{Conflict of Interest}\label{conflict-of-interest}

Navin Rajapriya and Kotaro Kawajiri are employees of AIZOTH Inc., the developer of the software used in this study.

\section*{Author Contributions}\label{author-contributions}

Navin Rajapriya: conceptualization, methodology, software, formal analysis, visualization, writing (original draft). Kotaro Kawajiri: conceptualization, supervision, writing (review and editing). All authors approved the final manuscript.

\section*{Acknowledgments}\label{acknowledgments}

The authors used GPT-6 Astra (OpenAI) to assist with language editing and improve the readability of the manuscript. All AI-assisted revisions were reviewed and approved by the authors, who take full responsibility for the final content.

\clearpage
\begin{center}
{\Large\bfseries Supporting Information\par}\vspace{0.5em}
{\large Thermodynamic Screening of Pharmaceutical Routes for Strongly Exothermic Steps Using Machine Learning\par}\vspace{0.5em}
Navin Rajapriya and Kotaro Kawajiri, AIZOTH Inc., Tsukuba, Japan
\end{center}
\section*{S1. Data Sets and Model Evaluation}\label{s1.-data-sets-and-model-evaluation}

{\small
\needspace{8\baselineskip}\textbf{Table S1.} Final data-set sizes. Enthalpies of vaporization are compiled reference values (Gharagheizi et al.); their experimental status was not verified against the original publication.

{\def\LTcaptype{none} 
\begin{longtable}[]{@{}
  >{\raggedright\arraybackslash}p{(\linewidth - 2\tabcolsep) * \real{0.5239}}
  >{\raggedleft\arraybackslash}p{(\linewidth - 2\tabcolsep) * \real{0.4761}}@{}}
\toprule\noalign{}
\begin{minipage}[b]{\linewidth}\raggedright
\textbf{Property}
\end{minipage} & \begin{minipage}[b]{\linewidth}\raggedleft
\textbf{Final entries}
\end{minipage} \\
\midrule\noalign{}
\endhead
\bottomrule\noalign{}
\endlastfoot
\ensuremath{\Delta}fH\ensuremath{^{\circ}}, S\ensuremath{^{\circ}} & 4827 \\
\ensuremath{\Delta}Hvap & 2498 \\
\ensuremath{\Delta}Hsub & 1142 \\
\ensuremath{\Delta}Hfus & 1012 \\
Tb & 12156 \\
Tm & 9536 \\
\end{longtable}
}
}

\textbf{Evaluation procedure.} We used grouped 10-fold cross-validation with GroupKFold(n\_splits=10, shuffle=True, random\_state=42) in scikit-learn 1.9.0. Groups combined entries sharing a full InChIKey, where SMILES was recovered exactly, or identical feature vectors. Before comparing feature vectors byte-for-byte, we replaced non-finite values and values with \textbar x\textbar{} \textgreater{} \ensuremath{10^{30}} by missing values. We merged overlapping groups by union-find and verified that neither groups nor identical feature vectors crossed fold boundaries.

Within each training fold, we selected the model with the lowest validation RMSE in the original units using GroupShuffleSplit(n\_splits=1, test\_size=0.15, random\_state=42). The candidates were XGBoost 3.3.0 (600 trees, learning rate 0.05, maximum depth 6, subsample 0.8, column sample 0.8) and random forest (600 trees, max\_features = sqrt, min\_samples\_leaf = 2), both with random\_state = 42. We refitted the selected model on the full training fold before predicting the test fold.

Median imputation was fitted only to training data. For \ensuremath{\Delta}Hfus, we also fitted QuantileTransformer(\allowbreak{}output\_distribution="normal", random\_state=42) to the training targets only. Solvent molar masses were calculated with RDKit Descriptors.MolWt (average molar mass, g/mol). The calculations are implemented in grouped\_nested\_cv.py, recompute\_downstream.py and recompute\_s1\_s3.py.

\begin{landscape}
{\scriptsize
\needspace{8\baselineskip}\textbf{Table S1b. Grouped, nested cross-validation for all property models.} MAE, RMSE and R\ensuremath{^{2}} are reported as mean \ensuremath{\pm} SD over ten folds. Structure-balanced metrics pool the out-of-fold predictions and weight each entry by the inverse of the number of entries for its structure, giving each structure equal total weight. The final column reports the number of folds selecting each model; RF denotes random forest.

{\def\LTcaptype{none} 
\begin{longtable}[]{@{}
  >{\raggedright\arraybackslash}p{(\linewidth - 16\tabcolsep) * \real{0.1307}}
  >{\raggedright\arraybackslash}p{(\linewidth - 16\tabcolsep) * \real{0.0899}}
  >{\raggedleft\arraybackslash}p{(\linewidth - 16\tabcolsep) * \real{0.0733}}
  >{\raggedleft\arraybackslash}p{(\linewidth - 16\tabcolsep) * \real{0.1267}}
  >{\raggedright\arraybackslash}p{(\linewidth - 16\tabcolsep) * \real{0.0798}}
  >{\raggedright\arraybackslash}p{(\linewidth - 16\tabcolsep) * \real{0.0849}}
  >{\raggedright\arraybackslash}p{(\linewidth - 16\tabcolsep) * \real{0.0938}}
  >{\raggedright\arraybackslash}p{(\linewidth - 16\tabcolsep) * \real{0.2049}}
  >{\raggedright\arraybackslash}p{(\linewidth - 16\tabcolsep) * \real{0.1160}}@{}}
\toprule\noalign{}
\begin{minipage}[b]{\linewidth}\raggedright
\textbf{Property}
\end{minipage} & \begin{minipage}[b]{\linewidth}\raggedright
\textbf{Unit}
\end{minipage} & \begin{minipage}[b]{\linewidth}\raggedleft
\textbf{n}
\end{minipage} & \begin{minipage}[b]{\linewidth}\raggedleft
\textbf{Structures (groups)}
\end{minipage} & \begin{minipage}[b]{\linewidth}\raggedright
\textbf{MAE}
\end{minipage} & \begin{minipage}[b]{\linewidth}\raggedright
\textbf{RMSE}
\end{minipage} & \begin{minipage}[b]{\linewidth}\raggedright
\textbf{R\ensuremath{^{2}}}
\end{minipage} & \begin{minipage}[b]{\linewidth}\raggedright
\textbf{RMSE / R\ensuremath{^{2}}, structure-balanced}
\end{minipage} & \begin{minipage}[b]{\linewidth}\raggedright
\textbf{Model chosen (folds)}
\end{minipage} \\
\midrule\noalign{}
\endhead
\bottomrule\noalign{}
\endlastfoot
\ensuremath{\Delta}fH\ensuremath{^{\circ}} (g, 298.15 K) & kJ/mol & 4827 & 4598 & 22.6 \ensuremath{\pm} 3.6 & 59.3 \ensuremath{\pm} 19.1 & 0.955 \ensuremath{\pm} 0.027 & 63.3 / 0.952 & XGBoost 10 \\
S\ensuremath{^{\circ}} (g, 298.15 K) & J/(mol K) & 4827 & 4598 & 11.4 \ensuremath{\pm} 1.6 & 30.2 \ensuremath{\pm} 10.6 & 0.988 \ensuremath{\pm} 0.009 & 32.1 / 0.989 & XGBoost 6, RF 4 \\
\ensuremath{\Delta}Hvap (298 K) & kJ/mol & 2498 & 2375 & 2.5 \ensuremath{\pm} 0.3 & 4.7 \ensuremath{\pm} 1.5 & 0.968 \ensuremath{\pm} 0.014 & 5.0 / 0.967 & XGBoost 10 \\
\ensuremath{\Delta}Hsub (298 K) & kJ/mol & 1142 & 1133 & 7.3 \ensuremath{\pm} 0.9 & 10.7 \ensuremath{\pm} 1.7 & 0.819 \ensuremath{\pm} 0.045 & 10.8 / 0.818 & XGBoost 10 \\
\ensuremath{\Delta}Hfus (Tm) & kJ/mol & 1012 & 1005 & 8.0 \ensuremath{\pm} 0.9 & 13.8 \ensuremath{\pm} 2.7 & 0.710 \ensuremath{\pm} 0.108 & 14.0 / 0.725 & XGBoost 10 \\
Tb & K & 12156 & 11550 & 25.1 \ensuremath{\pm} 0.8 & 42.2 \ensuremath{\pm} 1.8 & 0.726 \ensuremath{\pm} 0.029 & 43.0 / 0.719 & XGBoost 9, RF 1 \\
Tm & K & 9536 & 9458 & 26.0 \ensuremath{\pm} 0.6 & 36.7 \ensuremath{\pm} 1.6 & 0.818 \ensuremath{\pm} 0.020 & 36.6 / 0.820 & XGBoost 10 \\
\end{longtable}
}
}
\end{landscape}

\textbf{Model selection and deployment.} XGBoost was selected in all ten folds for formation and vaporization enthalpies, the two properties used in the main-text screening calculations. For entropy, six folds selected XGBoost and four selected random forest; for boiling point, nine selected XGBoost and one selected random forest (Table S1b). Deployed models were trained on all available data after model selection on an earlier single validation split. For fusion enthalpy, Table S1b reports the XGBoost procedure selected in all ten evaluation folds; the deployed model uses random forest. Fusion enthalpy is not used in the main-text calculations.

\section*{S2. Benchmark Reactions}\label{s2.-benchmark-reactions}

\begin{landscape}
{\scriptsize
\needspace{8\baselineskip}\textbf{Table S2. Benchmark reactions (gas phase, 298.15 K).} NIST-derived values: Hess\textquotesingle s law with NIST WebBook enthalpies of formation. Predicted: grouped out-of-fold predictions for species in the training data (49 of 50 predicted species), the deployed-model prediction for trans-2-butene, and tabulated values for selected small molecules. \ensuremath{\sigma} per predicted species = 30.5 kJ/mol. Sign resolved: \textbar \ensuremath{\Delta}rH\ensuremath{^{\circ}}\textbar{} \textgreater{} 2\ensuremath{\sigma}. Across the 43 reactions, the median absolute error relative to NIST-derived enthalpies is 25 kJ/mol. The screen resolves 22 reaction signs, all correctly, including 16 of 17 strongly exothermic reactions (94\%); 41 of 43 NIST-derived values lie within \ensuremath{\pm}2\ensuremath{\sigma}. In reaction SMILES, n*X denotes n molecules of X.

{\def\LTcaptype{none} 
\begin{longtable}[]{@{}
  >{\raggedright\arraybackslash}p{(\linewidth - 16\tabcolsep) * \real{0.0465}}
  >{\raggedright\arraybackslash}p{(\linewidth - 16\tabcolsep) * \real{0.1435}}
  >{\raggedright\arraybackslash}p{(\linewidth - 16\tabcolsep) * \real{0.1435}}
  >{\raggedright\arraybackslash}p{(\linewidth - 16\tabcolsep) * \real{0.1435}}
  >{\raggedleft\arraybackslash}p{(\linewidth - 16\tabcolsep) * \real{0.1226}}
  >{\raggedleft\arraybackslash}p{(\linewidth - 16\tabcolsep) * \real{0.0980}}
  >{\raggedleft\arraybackslash}p{(\linewidth - 16\tabcolsep) * \real{0.0898}}
  >{\raggedright\arraybackslash}p{(\linewidth - 16\tabcolsep) * \real{0.1391}}
  >{\raggedright\arraybackslash}p{(\linewidth - 16\tabcolsep) * \real{0.0735}}@{}}
\toprule\noalign{}
\begin{minipage}[b]{\linewidth}\raggedright
\textbf{ID}
\end{minipage} & \begin{minipage}[b]{\linewidth}\raggedright
\textbf{Reaction}
\end{minipage} & \begin{minipage}[b]{\linewidth}\raggedright
\textbf{Reaction SMILES}
\end{minipage} & \begin{minipage}[b]{\linewidth}\raggedright
\textbf{Class}
\end{minipage} & \begin{minipage}[b]{\linewidth}\raggedleft
\textbf{\ensuremath{\Delta}rH\ensuremath{^{\circ}} NIST-derived (kJ/mol)}
\end{minipage} & \begin{minipage}[b]{\linewidth}\raggedleft
\textbf{\ensuremath{\Delta}rH\ensuremath{^{\circ}} predicted (kJ/mol)}
\end{minipage} & \begin{minipage}[b]{\linewidth}\raggedleft
\textbf{2\ensuremath{\sigma} (kJ/mol)}
\end{minipage} & \begin{minipage}[b]{\linewidth}\raggedright
\textbf{Sign status}
\end{minipage} & \begin{minipage}[b]{\linewidth}\raggedright
\textbf{Within 2\ensuremath{\sigma}}
\end{minipage} \\
\midrule\noalign{}
\endhead
\bottomrule\noalign{}
\endlastfoot
R01 & nitrobenzene hydrogenation & {[}O-{]}\allowbreak{}{[}N+{]}\allowbreak{}(=O)\allowbreak{}c1ccccc1.\allowbreak{}3*{[}H{]}\allowbreak{}{[}H{]}\allowbreak{}\textgreater\kern0pt\textgreater\allowbreak{}Nc1ccccc1.\allowbreak{}2*O & strongly exothermic & \ensuremath{-}465.2 & \ensuremath{-}409.2 & 86.2 & resolved & yes \\
R02 & ethanol oxidation to acetic acid & CCO.\allowbreak{}O=O\textgreater\kern0pt\textgreater\allowbreak{}CC(=O)\allowbreak{}O.\allowbreak{}O & strongly exothermic & \ensuremath{-}440.8 & \ensuremath{-}374.4 & 86.2 & resolved & yes \\
R03 & nitromethane hydrogenation & C{[}N+{]}\allowbreak{}(=O)\allowbreak{}{[}O-{]}\allowbreak{}.\allowbreak{}3*{[}H{]}\allowbreak{}{[}H{]}\allowbreak{}\textgreater\kern0pt\textgreater\allowbreak{}CN.\allowbreak{}2*O & strongly exothermic & \ensuremath{-}426.2 & \ensuremath{-}444.9 & 86.2 & resolved & yes \\
R04 & isopropanol oxidation to acetone & 2*CC(C)\allowbreak{}O.\allowbreak{}O=O\textgreater\kern0pt\textgreater2*CC(C)\allowbreak{}=O.\allowbreak{}2*O & strongly exothermic & \ensuremath{-}376.1 & \ensuremath{-}212.9 & 172.4 & resolved & yes \\
R05 & ethylene epoxidation & 2*C=C.\allowbreak{}O=O\textgreater\kern0pt\textgreater2*C1CO1 & strongly exothermic & \ensuremath{-}210.1 & \ensuremath{-}185.3 & 172.4 & resolved & yes \\
R06 & benzene hydrogenation & c1ccccc1.\allowbreak{}3*{[}H{]}\allowbreak{}{[}H{]}\allowbreak{}\textgreater\kern0pt\textgreater\allowbreak{}C1CCCCC1 & strongly exothermic & \ensuremath{-}206 & \ensuremath{-}271.6 & 86.2 & resolved & yes \\
R07 & toluene hydrogenation & Cc1ccccc1.\allowbreak{}3*{[}H{]}\allowbreak{}{[}H{]}\allowbreak{}\textgreater\kern0pt\textgreater\allowbreak{}CC1CCCCC1 & strongly exothermic & \ensuremath{-}204.9 & \ensuremath{-}185.9 & 86.2 & resolved & yes \\
R08 & pyridine hydrogenation & c1ccncc1.\allowbreak{}3*{[}H{]}\allowbreak{}{[}H{]}\allowbreak{}\textgreater\kern0pt\textgreater\allowbreak{}C1CCNCC1 & strongly exothermic & \ensuremath{-}187.8 & \ensuremath{-}189.8 & 86.2 & resolved & yes \\
R09 & ethylene oxide hydrogenolysis & C1CO1.\allowbreak{}{[}H{]}\allowbreak{}{[}H{]}\allowbreak{}\textgreater\kern0pt\textgreater\allowbreak{}CCO & strongly exothermic & \ensuremath{-}181.4 & \ensuremath{-}162.7 & 86.2 & resolved & yes \\
R10 & acetylene semihydrogenation & C\#C.\allowbreak{}{[}H{]}\allowbreak{}{[}H{]}\allowbreak{}\textgreater\kern0pt\textgreater\allowbreak{}C=C & strongly exothermic & \ensuremath{-}175 & \ensuremath{-}262.1 & 86.2 & resolved & no \\
R11 & Diels-Alder butadiene + ethylene & C=CC=C.\allowbreak{}C=C\textgreater\kern0pt\textgreater\allowbreak{}C1=CCCCC1 & strongly exothermic & \ensuremath{-}165.5 & \ensuremath{-}123.5 & 105.6 & resolved & yes \\
R13 & ethylene hydrogenation & C=C.\allowbreak{}{[}H{]}\allowbreak{}{[}H{]}\allowbreak{}\textgreater\kern0pt\textgreater\allowbreak{}CC & strongly exothermic & \ensuremath{-}136.4 & \ensuremath{-}34.6 & 86.2 & unresolved & no \\
R14 & phenol hydrogenation to cyclohexanone & Oc1ccccc1.\allowbreak{}2*{[}H{]}\allowbreak{}{[}H{]}\allowbreak{}\textgreater\kern0pt\textgreater\allowbreak{}O=C1CCCCC1 & strongly exothermic & \ensuremath{-}134.7 & \ensuremath{-}120.2 & 86.2 & resolved & yes \\
R15 & benzene chlorination & c1ccccc1.\allowbreak{}ClCl\textgreater\kern0pt\textgreater\allowbreak{}Clc1ccccc1.\allowbreak{}Cl & strongly exothermic & \ensuremath{-}120.8 & \ensuremath{-}184.1 & 86.2 & resolved & yes \\
R16 & benzene nitration (HNO3) & c1ccccc1.\allowbreak{}O{[}N+{]}\allowbreak{}(=O)\allowbreak{}{[}O-{]}\allowbreak{}\textgreater\kern0pt\textgreater{[}O-{]}\allowbreak{}{[}N+{]}\allowbreak{}(=O)\allowbreak{}c1ccccc1.\allowbreak{}O & strongly exothermic & \ensuremath{-}121.9 & \ensuremath{-}200.6 & 86.2 & resolved & yes \\
R18 & cyclohexene hydrogenation & C1=CCCCC1.\allowbreak{}{[}H{]}\allowbreak{}{[}H{]}\allowbreak{}\textgreater\kern0pt\textgreater\allowbreak{}C1CCCCC1 & strongly exothermic & \ensuremath{-}118.8 & \ensuremath{-}139.9 & 86.2 & resolved & yes \\
R19 & benzene ethylation & c1ccccc1.\allowbreak{}C=C\textgreater\kern0pt\textgreater\allowbreak{}CCc1ccccc1 & strongly exothermic & \ensuremath{-}105.5 & \ensuremath{-}106.3 & 105.6 & resolved & yes \\
R20 & methane chlorination & C.\allowbreak{}ClCl\textgreater\kern0pt\textgreater\allowbreak{}CCl.\allowbreak{}Cl & moderate & \ensuremath{-}99.6 & \ensuremath{-}64.1 & 61 & resolved & yes \\
R21 & formaldehyde hydrogenation & C=O.\allowbreak{}{[}H{]}\allowbreak{}{[}H{]}\allowbreak{}\textgreater\kern0pt\textgreater\allowbreak{}CO & moderate & \ensuremath{-}96.4 & \ensuremath{-}91.4 & 86.2 & resolved & yes \\
R23 & CO hydrogenation to methanol & {[}C-{]}\allowbreak{}\#{[}O+{]}\allowbreak{}.\allowbreak{}2*{[}H{]}\allowbreak{}{[}H{]}\allowbreak{}\textgreater\kern0pt\textgreater\allowbreak{}CO & moderate & \ensuremath{-}94.5 & \ensuremath{-}80.7 & 61 & resolved & yes \\
R24 & acetyl chloride + methylamine & CC(Cl)\allowbreak{}=O.\allowbreak{}CN\textgreater\kern0pt\textgreater\allowbreak{}CNC(C)\allowbreak{}=O.\allowbreak{}Cl & moderate & \ensuremath{-}65.5 & \ensuremath{-}35.3 & 105.6 & unresolved & yes \\
R25 & acetonitrile hydration to acetamide & CC\#N.\allowbreak{}O\textgreater\kern0pt\textgreater\allowbreak{}CC(N)\allowbreak{}=O & moderate & \ensuremath{-}70.5 & \ensuremath{-}91.3 & 86.2 & resolved & yes \\
R26 & acetaldehyde hydrogenation & CC=O.\allowbreak{}{[}H{]}\allowbreak{}{[}H{]}\allowbreak{}\textgreater\kern0pt\textgreater\allowbreak{}CCO & moderate & \ensuremath{-}63.3 & \ensuremath{-}87.9 & 86.2 & resolved & yes \\
R27 & isobutene + methanol to MTBE & CC(C)\allowbreak{}=C.\allowbreak{}CO\textgreater\kern0pt\textgreater\allowbreak{}COC(C)\allowbreak{}(C)\allowbreak{}C & moderate & \ensuremath{-}60.3 & \ensuremath{-}44.4 & 105.6 & unresolved & yes \\
R28 & cyclohexanone hydrogenation & O=C1CCCCC1.\allowbreak{}{[}H{]}\allowbreak{}{[}H{]}\allowbreak{}\textgreater\kern0pt\textgreater\allowbreak{}OC1CCCCC1 & moderate & \ensuremath{-}58.9 & \ensuremath{-}72.1 & 86.2 & unresolved & yes \\
R29 & acetone hydrogenation & CC(C)\allowbreak{}=O.\allowbreak{}{[}H{]}\allowbreak{}{[}H{]}\allowbreak{}\textgreater\kern0pt\textgreater\allowbreak{}CC(C)\allowbreak{}O & moderate & \ensuremath{-}53.8 & \ensuremath{-}135.4 & 86.2 & resolved & yes \\
R30 & isobutene hydration & CC(C)\allowbreak{}=C.\allowbreak{}O\textgreater\kern0pt\textgreater\allowbreak{}CC(C)\allowbreak{}(C)\allowbreak{}O & moderate & \ensuremath{-}52.9 & \ensuremath{-}69.7 & 86.2 & unresolved & yes \\
R31 & CO2 hydrogenation to methanol & O=C=O.\allowbreak{}3*{[}H{]}\allowbreak{}{[}H{]}\allowbreak{}\textgreater\kern0pt\textgreater\allowbreak{}CO.\allowbreak{}O & moderate & \ensuremath{-}53.3 & \ensuremath{-}39.5 & 61 & unresolved & yes \\
R32 & ethylene hydration & C=C.\allowbreak{}O\textgreater\kern0pt\textgreater\allowbreak{}CCO & moderate & \ensuremath{-}44.6 & \ensuremath{-}13.6 & 86.2 & unresolved & yes \\
R33 & acetyl chloride + NH3 & CC(Cl)\allowbreak{}=O.\allowbreak{}N\textgreater\kern0pt\textgreater\allowbreak{}CC(N)\allowbreak{}=O.\allowbreak{}Cl & moderate & \ensuremath{-}33.4 & \ensuremath{-}4.1 & 86.2 & unresolved & yes \\
R35 & acetic acid + methylamine amidation & CC(=O)\allowbreak{}O.\allowbreak{}CN\textgreater\kern0pt\textgreater\allowbreak{}CNC(C)\allowbreak{}=O.\allowbreak{}O & moderate & \ensuremath{-}33.3 & \ensuremath{-}59.5 & 105.6 & unresolved & yes \\
R36 & cyclopropane isomerization to propene & C1CC1\textgreater\kern0pt\textgreater\allowbreak{}C=CC & moderate & \ensuremath{-}32.9 & \ensuremath{-}26.8 & 86.2 & unresolved & yes \\
R38 & ethanol dehydration to diethyl ether & 2*CCO\textgreater\kern0pt\textgreater\allowbreak{}CCOCC.\allowbreak{}O & near-thermoneutral & \ensuremath{-}26.5 & 5.3 & 136.2 & unresolved & yes \\
R39 & methanol dehydration to DME & 2*CO\textgreater\kern0pt\textgreater\allowbreak{}COC.\allowbreak{}O & near-thermoneutral & \ensuremath{-}15.9 & \ensuremath{-}73 & 136.2 & unresolved & yes \\
R40 & Fischer esterification ethyl acetate & CC(=O)\allowbreak{}O.\allowbreak{}CCO\textgreater\kern0pt\textgreater\allowbreak{}CCOC(C)\allowbreak{}=O.\allowbreak{}O & near-thermoneutral & \ensuremath{-}20.3 & \ensuremath{-}33.7 & 105.6 & unresolved & yes \\
R41 & methanol amination & CO.\allowbreak{}N\textgreater\kern0pt\textgreater\allowbreak{}CN.\allowbreak{}O & near-thermoneutral & \ensuremath{-}14.4 & \ensuremath{-}35.1 & 86.2 & unresolved & yes \\
R43 & 1-butene to trans-2-butene & C=CCC\textgreater\kern0pt\textgreater\allowbreak{}C/C=C/C & near-thermoneutral & \ensuremath{-}10.2 & \ensuremath{-}19.8 & 86.2 & unresolved & yes \\
R44 & ethylbenzene to o-xylene & CCc1ccccc1\textgreater\kern0pt\textgreater\allowbreak{}Cc1ccccc1C & near-thermoneutral & \ensuremath{-}10.8 & \ensuremath{-}20.7 & 86.2 & unresolved & yes \\
R45 & n-butane isomerization & CCCC\textgreater\kern0pt\textgreater\allowbreak{}CC(C)\allowbreak{}C & near-thermoneutral & \ensuremath{-}8.6 & 6 & 86.2 & unresolved & yes \\
R46 & n-pentane isomerization & CCCCC\textgreater\kern0pt\textgreater\allowbreak{}CCC(C)\allowbreak{}C & near-thermoneutral & \ensuremath{-}6.9 & 18.5 & 86.2 & unresolved & yes \\
R47 & acetic acid + ammonia amidation & CC(=O)\allowbreak{}O.\allowbreak{}N\textgreater\kern0pt\textgreater\allowbreak{}CC(N)\allowbreak{}=O.\allowbreak{}O & near-thermoneutral & \ensuremath{-}1.2 & \ensuremath{-}28.2 & 86.2 & unresolved & yes \\
R48 & o-xylene to p-xylene & Cc1ccccc1C\textgreater\kern0pt\textgreater\allowbreak{}Cc1ccc(C)\allowbreak{}cc1 & near-thermoneutral & \ensuremath{-}1.1 & \ensuremath{-}10 & 86.2 & unresolved & yes \\
R49 & cyclohexane to methylcyclopentane & C1CCCCC1\textgreater\kern0pt\textgreater\allowbreak{}CC1CCCC1 & near-thermoneutral & 16.4 & 55.8 & 86.2 & unresolved & yes \\
\end{longtable}
}
}
\end{landscape}

{\small
\needspace{8\baselineskip}\textbf{Table S2b. Compiled reactions excluded from the benchmark.}

{\def\LTcaptype{none} 
\begin{longtable}[]{@{}
  >{\raggedright\arraybackslash}p{(\linewidth - 4\tabcolsep) * \real{0.1551}}
  >{\raggedright\arraybackslash}p{(\linewidth - 4\tabcolsep) * \real{0.3843}}
  >{\raggedright\arraybackslash}p{(\linewidth - 4\tabcolsep) * \real{0.4606}}@{}}
\toprule\noalign{}
\begin{minipage}[b]{\linewidth}\raggedright
\textbf{ID}
\end{minipage} & \begin{minipage}[b]{\linewidth}\raggedright
\textbf{Reaction}
\end{minipage} & \begin{minipage}[b]{\linewidth}\raggedright
\textbf{Reason}
\end{minipage} \\
\midrule\noalign{}
\endhead
\bottomrule\noalign{}
\endlastfoot
R17 & acetonitrile hydrogenation & reference-data criteria not met: the only gas-phase \ensuremath{\Delta}fH\ensuremath{^{\circ}} of ethylamine found is a single early value derived from a liquid-phase measurement \\
R42 & formic acid + methanol esterification & reference-data criteria not met: gas-phase \ensuremath{\Delta}fH\ensuremath{^{\circ}} of methyl formate spans \ensuremath{-}336.9 to \ensuremath{-}362 kJ/mol across sources \\
R37 & isopropanol dehydrogenation & exact reverse of R29 (acetone hydrogenation); not an independent test \\
R12, R22, R34 & -- & all species tabulated; no prediction tested \\
\end{longtable}
}
}

\textbf{Shared species.} 19 of 50 predicted species occur in more than one benchmark reaction: CCO (R02, R09, R26, R32, R38, R40); C=C (R05, R10, R11, R13, R19, R32); CO (R21, R23, R27, R31, R39, R41); CC(=O)O (R02, R35, R40, R47); CN (R03, R24, R35, R41); c1ccccc1 (R06, R15, R16, R19); C1CCCCC1 (R06, R18, R49); CC(N)=O (R25, R33, R47); O={[}N+{]}({[}O-{]})c1ccccc1 (R01, R16); CC(C)O (R04, R29); CC(C)=O (R04, R29); C1CO1 (R05, R09); C1=CCCCC1 (R11, R18); O=C1CCCCC1 (R14, R28); CCc1ccccc1 (R19, R44); CC(=O)Cl (R24, R33); CNC(C)=O (R24, R35); C=C(C)C (R27, R30); Cc1ccccc1C (R44, R48). Linked through shared species, 32 of the 43 reactions form one connected group, so the reaction outcomes are not independent.

\textbf{Benchmark with the all-data \ensuremath{\sigma}.} With \ensuremath{\sigma} = 62.0 kJ/mol (pooled out-of-fold RMSE over all 4,827 \ensuremath{\Delta}fH\ensuremath{^{\circ}} entries), 9 of 43 reaction signs are resolved, 0 with the wrong sign, and 43 of 43 NIST-derived values lie within \ensuremath{\pm}2\ensuremath{\sigma}. The main text uses the domain-restricted \ensuremath{\sigma} (30.5 kJ/mol) because it matches the chemistry of the case studies; results for both values were available when that choice was made.

\section*{S3. Case Studies}\label{s3.-case-studies}

\begin{landscape}
{\scriptsize
\needspace{8\baselineskip}\textbf{Table S3a. Nitroarene reductions}, ArNO\ensuremath{_{2}} + 3 H\ensuremath{_{2}} \ensuremath{\rightarrow} ArNH\ensuremath{_{2}} + 2 H\ensuremath{_{2}}O (gas phase, 298.15 K).

{\def\LTcaptype{none} 
\begin{longtable}[]{@{}
  >{\raggedright\arraybackslash}p{(\linewidth - 12\tabcolsep) * \real{0.1785}}
  >{\raggedright\arraybackslash}p{(\linewidth - 12\tabcolsep) * \real{0.2133}}
  >{\raggedright\arraybackslash}p{(\linewidth - 12\tabcolsep) * \real{0.1310}}
  >{\raggedleft\arraybackslash}p{(\linewidth - 12\tabcolsep) * \real{0.1071}}
  >{\raggedleft\arraybackslash}p{(\linewidth - 12\tabcolsep) * \real{0.1071}}
  >{\raggedleft\arraybackslash}p{(\linewidth - 12\tabcolsep) * \real{0.0973}}
  >{\raggedright\arraybackslash}p{(\linewidth - 12\tabcolsep) * \real{0.1657}}@{}}
\toprule\noalign{}
\begin{minipage}[b]{\linewidth}\raggedright
\textbf{Substrate}
\end{minipage} & \begin{minipage}[b]{\linewidth}\raggedright
\textbf{Reaction SMILES}
\end{minipage} & \begin{minipage}[b]{\linewidth}\raggedright
\textbf{Prediction source}
\end{minipage} & \begin{minipage}[b]{\linewidth}\raggedleft
\textbf{\ensuremath{\Delta}rH\ensuremath{^{\circ}} (kJ/mol)}
\end{minipage} & \begin{minipage}[b]{\linewidth}\raggedleft
\textbf{\ensuremath{\sigma} (kJ/mol)}
\end{minipage} & \begin{minipage}[b]{\linewidth}\raggedleft
\textbf{kJ per kg product}
\end{minipage} & \begin{minipage}[b]{\linewidth}\raggedright
\textbf{Sign status}
\end{minipage} \\
\midrule\noalign{}
\endhead
\bottomrule\noalign{}
\endlastfoot
Nitrobenzene & {[}O-{]}\allowbreak{}{[}N+{]}\allowbreak{}(=O)\allowbreak{}c1ccccc1.\allowbreak{}3*{[}H{]}\allowbreak{}{[}H{]}\allowbreak{}\textgreater\kern0pt\textgreater\allowbreak{}Nc1ccccc1.\allowbreak{}2*O & held-out & \ensuremath{-}409.2 & 43.1 & \ensuremath{-}4394 & resolved \\
4-Cl-nitrobenzene & {[}O-{]}\allowbreak{}{[}N+{]}\allowbreak{}(=O)\allowbreak{}c1ccc(Cl)\allowbreak{}cc1.\allowbreak{}3*{[}H{]}\allowbreak{}{[}H{]}\allowbreak{}\textgreater\kern0pt\textgreater\allowbreak{}Nc1ccc(Cl)\allowbreak{}cc1.\allowbreak{}2*O & held-out & \ensuremath{-}492.3 & 43.1 & \ensuremath{-}3859 & resolved \\
3-Cl-4-F-nitrobenzene & {[}O-{]}\allowbreak{}{[}N+{]}\allowbreak{}(=O)\allowbreak{}c1ccc(F)\allowbreak{}c(Cl)\allowbreak{}c1.\allowbreak{}3*{[}H{]}\allowbreak{}{[}H{]}\allowbreak{}\textgreater\kern0pt\textgreater\allowbreak{}Nc1ccc(F)\allowbreak{}c(Cl)\allowbreak{}c1.\allowbreak{}2*O & deployed model & \ensuremath{-}567.9 & 43.1 & \ensuremath{-}3901 & resolved \\
Ethyl 4-nitrobenzoate & CCOC(=O)\allowbreak{}c1ccc({[}N+{]}\allowbreak{}(=O)\allowbreak{}{[}O-{]}\allowbreak{})\allowbreak{}cc1.\allowbreak{}3*{[}H{]}\allowbreak{}{[}H{]}\allowbreak{}\textgreater\kern0pt\textgreater\allowbreak{}CCOC(=O)\allowbreak{}c1ccc(N)\allowbreak{}cc1.\allowbreak{}2*O & deployed model & \ensuremath{-}428.7 & 43.1 & \ensuremath{-}2595 & resolved \\
2-Cl-5-nitropyridine & {[}O-{]}\allowbreak{}{[}N+{]}\allowbreak{}(=O)\allowbreak{}c1ccc(Cl)\allowbreak{}nc1.\allowbreak{}3*{[}H{]}\allowbreak{}{[}H{]}\allowbreak{}\textgreater\kern0pt\textgreater\allowbreak{}Nc1ccc(Cl)\allowbreak{}nc1.\allowbreak{}2*O & deployed model & \ensuremath{-}422.2 & 43.1 & \ensuremath{-}3284 & resolved \\
2-MeO-5-nitropyridine & COc1ccc({[}N+{]}\allowbreak{}(=O)\allowbreak{}{[}O-{]}\allowbreak{})\allowbreak{}cn1.\allowbreak{}3*{[}H{]}\allowbreak{}{[}H{]}\allowbreak{}\textgreater\kern0pt\textgreater\allowbreak{}COc1ccc(N)\allowbreak{}cn1.\allowbreak{}2*O & deployed model & \ensuremath{-}399.9 & 43.1 & \ensuremath{-}3222 & resolved \\
\end{longtable}
}
}
\end{landscape}

\begin{landscape}
{\scriptsize
\needspace{8\baselineskip}\textbf{Table S3b. Process solvents: vaporization energy \ensuremath{\Delta}Hvap(298 K)/M}, \ensuremath{\sigma} = 4.8 kJ/mol divided by M.

{\def\LTcaptype{none} 
\begin{longtable}[]{@{}
  >{\raggedright\arraybackslash}p{(\linewidth - 12\tabcolsep) * \real{0.0974}}
  >{\raggedright\arraybackslash}p{(\linewidth - 12\tabcolsep) * \real{0.1533}}
  >{\raggedleft\arraybackslash}p{(\linewidth - 12\tabcolsep) * \real{0.0973}}
  >{\raggedleft\arraybackslash}p{(\linewidth - 12\tabcolsep) * \real{0.1071}}
  >{\raggedleft\arraybackslash}p{(\linewidth - 12\tabcolsep) * \real{0.1462}}
  >{\raggedleft\arraybackslash}p{(\linewidth - 12\tabcolsep) * \real{0.0973}}
  >{\raggedright\arraybackslash}p{(\linewidth - 12\tabcolsep) * \real{0.3014}}@{}}
\toprule\noalign{}
\begin{minipage}[b]{\linewidth}\raggedright
\textbf{Solvent}
\end{minipage} & \begin{minipage}[b]{\linewidth}\raggedright
\textbf{SMILES}
\end{minipage} & \begin{minipage}[b]{\linewidth}\raggedleft
\textbf{M (g/mol)}
\end{minipage} & \begin{minipage}[b]{\linewidth}\raggedleft
\textbf{\ensuremath{\Delta}Hvap (kJ/mol)}
\end{minipage} & \begin{minipage}[b]{\linewidth}\raggedleft
\textbf{Vaporization energy (MJ/kg)}
\end{minipage} & \begin{minipage}[b]{\linewidth}\raggedleft
\textbf{\ensuremath{\sigma} (MJ/kg)}
\end{minipage} & \begin{minipage}[b]{\linewidth}\raggedright
\textbf{Held-out prediction}
\end{minipage} \\
\midrule\noalign{}
\endhead
\bottomrule\noalign{}
\endlastfoot
DCM & ClCCl & 84.93 & 29.9 & 0.352 & 0.056 & yes (in training data) \\
CPME & COC1CCCC1 & 100.16 & 35.7 & 0.357 & 0.047 & no (deployed model; application) \\
2-MeTHF & CC1CCCO1 & 86.13 & 32.9 & 0.382 & 0.055 & yes (in training data) \\
EtOAc & CCOC(C)\allowbreak{}=O & 88.11 & 36.4 & 0.414 & 0.054 & yes (in training data) \\
Cyrene & O=C1CCC2COC1O2 & 128.13 & 61.8 & 0.483 & 0.037 & no (deployed model; application) \\
GVL & CC1CCC(=O)\allowbreak{}O1 & 100.12 & 55.9 & 0.558 & 0.048 & yes (in training data) \\
NMP & CN1CCCC1=O & 99.13 & 58.7 & 0.592 & 0.048 & yes (in training data) \\
DMF & CN(C)\allowbreak{}C=O & 73.09 & 45.1 & 0.618 & 0.065 & yes (in training data) \\
\end{longtable}
}
}
\end{landscape}

\begin{landscape}
{\scriptsize
\needspace{8\baselineskip}\textbf{Table S3c. Routes to 1-benzylpiperidin-4-ol (reactions as written).} Both routes have resolved exothermic signs. The predicted difference, C1 \ensuremath{-} C2 = \ensuremath{-}29.3 kJ/mol, is smaller than 2\ensuremath{\sigma} = 86.2 kJ/mol and is therefore unresolved. Shared piperidin-4-ol and product contributions cancel in the difference, leaving benzaldehyde and benzyl chloride as the only predicted species contributing to its uncertainty.

{\def\LTcaptype{none} 
\begin{longtable}[]{@{}
  >{\raggedright\arraybackslash}p{(\linewidth - 10\tabcolsep) * \real{0.1902}}
  >{\raggedright\arraybackslash}p{(\linewidth - 10\tabcolsep) * \real{0.3326}}
  >{\raggedleft\arraybackslash}p{(\linewidth - 10\tabcolsep) * \real{0.1071}}
  >{\raggedleft\arraybackslash}p{(\linewidth - 10\tabcolsep) * \real{0.1071}}
  >{\raggedleft\arraybackslash}p{(\linewidth - 10\tabcolsep) * \real{0.0973}}
  >{\raggedright\arraybackslash}p{(\linewidth - 10\tabcolsep) * \real{0.1657}}@{}}
\toprule\noalign{}
\begin{minipage}[b]{\linewidth}\raggedright
\textbf{Route}
\end{minipage} & \begin{minipage}[b]{\linewidth}\raggedright
\textbf{Reaction SMILES}
\end{minipage} & \begin{minipage}[b]{\linewidth}\raggedleft
\textbf{\ensuremath{\Delta}rH\ensuremath{^{\circ}} (kJ/mol)}
\end{minipage} & \begin{minipage}[b]{\linewidth}\raggedleft
\textbf{\ensuremath{\sigma} (kJ/mol)}
\end{minipage} & \begin{minipage}[b]{\linewidth}\raggedleft
\textbf{kJ per kg product}
\end{minipage} & \begin{minipage}[b]{\linewidth}\raggedright
\textbf{Sign status}
\end{minipage} \\
\midrule\noalign{}
\endhead
\bottomrule\noalign{}
\endlastfoot
C1: reductive amination & OC1CCNCC1.\allowbreak{}O=Cc1ccccc1.\allowbreak{}{[}H{]}\allowbreak{}{[}H{]}\allowbreak{}\textgreater\kern0pt\textgreater\allowbreak{}OC1CCN(Cc2ccccc2)\allowbreak{}CC1.\allowbreak{}O & \ensuremath{-}172.6 & 52.8 & \ensuremath{-}902 & resolved \\
C2: alkylation & OC1CCNCC1.\allowbreak{}ClCc1ccccc1\textgreater\kern0pt\textgreater\allowbreak{}OC1CCN(Cc2ccccc2)\allowbreak{}CC1.\allowbreak{}Cl & \ensuremath{-}143.3 & 52.8 & \ensuremath{-}749 & resolved \\
\end{longtable}
}
}
\end{landscape}

{\small
\needspace{8\baselineskip}\textbf{Table S3d. Pairwise differences between nitroarene reductions.} 4 of 15 differences are resolved under the independent-error assumption. The shared H\ensuremath{_{2}} and H\ensuremath{_{2}}O values are tabulated. Correlations between prediction errors for structurally similar species are not included.

{\def\LTcaptype{none} 
\begin{longtable}[]{@{}
  >{\raggedright\arraybackslash}p{(\linewidth - 8\tabcolsep) * \real{0.2792}}
  >{\raggedright\arraybackslash}p{(\linewidth - 8\tabcolsep) * \real{0.2792}}
  >{\raggedleft\arraybackslash}p{(\linewidth - 8\tabcolsep) * \real{0.1640}}
  >{\raggedleft\arraybackslash}p{(\linewidth - 8\tabcolsep) * \real{0.1387}}
  >{\raggedright\arraybackslash}p{(\linewidth - 8\tabcolsep) * \real{0.1387}}@{}}
\toprule\noalign{}
\begin{minipage}[b]{\linewidth}\raggedright
\textbf{Substrate A}
\end{minipage} & \begin{minipage}[b]{\linewidth}\raggedright
\textbf{Substrate B}
\end{minipage} & \begin{minipage}[b]{\linewidth}\raggedleft
\textbf{Difference (kJ/mol)}
\end{minipage} & \begin{minipage}[b]{\linewidth}\raggedleft
\textbf{2\ensuremath{\sigma} (kJ/mol)}
\end{minipage} & \begin{minipage}[b]{\linewidth}\raggedright
\textbf{Resolved}
\end{minipage} \\
\midrule\noalign{}
\endhead
\bottomrule\noalign{}
\endlastfoot
Nitrobenzene & 4-Cl-nitrobenzene & 83.1 & 121.9 & no \\
Nitrobenzene & 3-Cl-4-F-nitrobenzene & 158.7 & 121.9 & yes \\
Nitrobenzene & Ethyl 4-nitrobenzoate & 19.5 & 121.9 & no \\
Nitrobenzene & 2-Cl-5-nitropyridine & 13 & 121.9 & no \\
Nitrobenzene & 2-MeO-5-nitropyridine & \ensuremath{-}9.3 & 121.9 & no \\
4-Cl-nitrobenzene & 3-Cl-4-F-nitrobenzene & 75.6 & 121.9 & no \\
4-Cl-nitrobenzene & Ethyl 4-nitrobenzoate & \ensuremath{-}63.6 & 121.9 & no \\
4-Cl-nitrobenzene & 2-Cl-5-nitropyridine & \ensuremath{-}70.1 & 121.9 & no \\
4-Cl-nitrobenzene & 2-MeO-5-nitropyridine & \ensuremath{-}92.4 & 121.9 & no \\
3-Cl-4-F-nitrobenzene & Ethyl 4-nitrobenzoate & \ensuremath{-}139.2 & 121.9 & yes \\
3-Cl-4-F-nitrobenzene & 2-Cl-5-nitropyridine & \ensuremath{-}145.7 & 121.9 & yes \\
3-Cl-4-F-nitrobenzene & 2-MeO-5-nitropyridine & \ensuremath{-}168 & 121.9 & yes \\
Ethyl 4-nitrobenzoate & 2-Cl-5-nitropyridine & \ensuremath{-}6.5 & 121.9 & no \\
Ethyl 4-nitrobenzoate & 2-MeO-5-nitropyridine & \ensuremath{-}28.8 & 121.9 & no \\
2-Cl-5-nitropyridine & 2-MeO-5-nitropyridine & \ensuremath{-}22.3 & 121.9 & no \\
\end{longtable}
}
}

{\small
\needspace{8\baselineskip}\textbf{Table S3e. Pairwise differences in solvent vaporization energy.} 13 of 28 differences are resolved under the independent-error assumption. The GVL--EtOAc difference is just above the resolution threshold.

{\def\LTcaptype{none} 
\begin{longtable}[]{@{}
  >{\raggedright\arraybackslash}p{(\linewidth - 8\tabcolsep) * \real{0.1852}}
  >{\raggedright\arraybackslash}p{(\linewidth - 8\tabcolsep) * \real{0.1851}}
  >{\raggedleft\arraybackslash}p{(\linewidth - 8\tabcolsep) * \real{0.2409}}
  >{\raggedleft\arraybackslash}p{(\linewidth - 8\tabcolsep) * \real{0.1851}}
  >{\raggedright\arraybackslash}p{(\linewidth - 8\tabcolsep) * \real{0.2037}}@{}}
\toprule\noalign{}
\begin{minipage}[b]{\linewidth}\raggedright
\textbf{Solvent A}
\end{minipage} & \begin{minipage}[b]{\linewidth}\raggedright
\textbf{Solvent B}
\end{minipage} & \begin{minipage}[b]{\linewidth}\raggedleft
\textbf{Difference (MJ/kg)}
\end{minipage} & \begin{minipage}[b]{\linewidth}\raggedleft
\textbf{2\ensuremath{\sigma} (MJ/kg)}
\end{minipage} & \begin{minipage}[b]{\linewidth}\raggedright
\textbf{Resolved}
\end{minipage} \\
\midrule\noalign{}
\endhead
\bottomrule\noalign{}
\endlastfoot
DCM & CPME & \ensuremath{-}0.005 & 0.147 & no \\
DCM & 2-MeTHF & \ensuremath{-}0.03 & 0.157 & no \\
DCM & EtOAc & \ensuremath{-}0.062 & 0.156 & no \\
DCM & Cyrene & \ensuremath{-}0.131 & 0.134 & no \\
DCM & GVL & \ensuremath{-}0.206 & 0.147 & yes \\
DCM & NMP & \ensuremath{-}0.24 & 0.148 & yes \\
DCM & DMF & \ensuremath{-}0.266 & 0.172 & yes \\
CPME & 2-MeTHF & \ensuremath{-}0.025 & 0.146 & no \\
CPME & EtOAc & \ensuremath{-}0.057 & 0.144 & no \\
CPME & Cyrene & \ensuremath{-}0.126 & 0.121 & yes \\
CPME & GVL & \ensuremath{-}0.201 & 0.134 & yes \\
CPME & NMP & \ensuremath{-}0.235 & 0.135 & yes \\
CPME & DMF & \ensuremath{-}0.261 & 0.161 & yes \\
2-MeTHF & EtOAc & \ensuremath{-}0.032 & 0.154 & no \\
2-MeTHF & Cyrene & \ensuremath{-}0.101 & 0.133 & no \\
2-MeTHF & GVL & \ensuremath{-}0.177 & 0.146 & yes \\
2-MeTHF & NMP & \ensuremath{-}0.21 & 0.146 & yes \\
2-MeTHF & DMF & \ensuremath{-}0.236 & 0.171 & yes \\
EtOAc & Cyrene & \ensuremath{-}0.069 & 0.131 & no \\
EtOAc & GVL & \ensuremath{-}0.145 & 0.144 & yes \\
EtOAc & NMP & \ensuremath{-}0.178 & 0.144 & yes \\
EtOAc & DMF & \ensuremath{-}0.204 & 0.169 & yes \\
Cyrene & GVL & \ensuremath{-}0.076 & 0.121 & no \\
Cyrene & NMP & \ensuremath{-}0.109 & 0.121 & no \\
Cyrene & DMF & \ensuremath{-}0.135 & 0.15 & no \\
GVL & NMP & \ensuremath{-}0.034 & 0.135 & no \\
GVL & DMF & \ensuremath{-}0.059 & 0.161 & no \\
NMP & DMF & \ensuremath{-}0.026 & 0.162 & no \\
\end{longtable}
}
}

\begin{landscape}
{\scriptsize
\needspace{8\baselineskip}\textbf{Table S3f. Species-level inputs for the case studies.} Formation enthalpies used in the Hess sums for Tables S3a and S3c. Held-out values are grouped out-of-fold predictions for species in the training data; deployed values are predictions for species absent from those data. Tabulated values are taken from NIST-JANAF/CODATA. Each predicted species is assigned \ensuremath{\sigma} = 30.5 kJ/mol; tabulated species are assigned no model uncertainty. Up to three decimal places are retained to reproduce the reaction sums, without implying that level of predictive accuracy.

{\def\LTcaptype{none} 
\begin{longtable}[]{@{}
  >{\raggedright\arraybackslash}p{(\linewidth - 6\tabcolsep) * \real{0.3143}}
  >{\raggedright\arraybackslash}p{(\linewidth - 6\tabcolsep) * \real{0.4560}}
  >{\raggedright\arraybackslash}p{(\linewidth - 6\tabcolsep) * \real{0.1158}}
  >{\raggedleft\arraybackslash}p{(\linewidth - 6\tabcolsep) * \real{0.1139}}@{}}
\toprule\noalign{}
\begin{minipage}[b]{\linewidth}\raggedright
\textbf{Species (SMILES)}
\end{minipage} & \begin{minipage}[b]{\linewidth}\raggedright
\textbf{Used in}
\end{minipage} & \begin{minipage}[b]{\linewidth}\raggedright
\textbf{Source}
\end{minipage} & \begin{minipage}[b]{\linewidth}\raggedleft
\textbf{\ensuremath{\Delta}fH\ensuremath{^{\circ}} (g, 298.15 K) (kJ/mol)}
\end{minipage} \\
\midrule\noalign{}
\endhead
\bottomrule\noalign{}
\endlastfoot
CCOC(=O)\allowbreak{}c1ccc(N)\allowbreak{}cc1 & Ethyl 4-nitrobenzoate & deployed & \ensuremath{-}381.536 \\
CCOC(=O)\allowbreak{}c1ccc({[}N+{]}\allowbreak{}(=O)\allowbreak{}{[}O-{]}\allowbreak{})\allowbreak{}cc1 & Ethyl 4-nitrobenzoate & deployed & \ensuremath{-}436.51 \\
COc1ccc(N)\allowbreak{}cn1 & 2-MeO-5-nitropyridine & deployed & \ensuremath{-}112.415 \\
COc1ccc({[}N+{]}\allowbreak{}(=O)\allowbreak{}{[}O-{]}\allowbreak{})\allowbreak{}cn1 & 2-MeO-5-nitropyridine & deployed & \ensuremath{-}196.126 \\
Nc1ccc(Cl)\allowbreak{}nc1 & 2-Cl-5-nitropyridine & deployed & 71.079 \\
Nc1ccc(F)\allowbreak{}c(Cl)\allowbreak{}c1 & 3-Cl-4-F-nitrobenzene & deployed & \ensuremath{-}103.7 \\
O={[}N+{]}\allowbreak{}({[}O-{]}\allowbreak{})\allowbreak{}c1ccc(Cl)\allowbreak{}nc1 & 2-Cl-5-nitropyridine & deployed & 9.582 \\
O={[}N+{]}\allowbreak{}({[}O-{]}\allowbreak{})\allowbreak{}c1ccc(F)\allowbreak{}c(Cl)\allowbreak{}c1 & 3-Cl-4-F-nitrobenzene & deployed & \ensuremath{-}19.445 \\
OC1CCN(Cc2ccccc2)\allowbreak{}CC1 & C1: reductive amination; C2: alkylation & deployed & \ensuremath{-}243.616 \\
OC1CCNCC1 & C1: reductive amination; C2: alkylation & deployed & \ensuremath{-}255.119 \\
ClCc1ccccc1 & C2: alkylation & held-out & 62.49 \\
Nc1ccc(Cl)\allowbreak{}cc1 & 4-Cl-nitrobenzene & held-out & 41.102 \\
Nc1ccccc1 & Nitrobenzene & held-out & 128.929 \\
O=Cc1ccccc1 & C1: reductive amination & held-out & \ensuremath{-}57.727 \\
O={[}N+{]}\allowbreak{}({[}O-{]}\allowbreak{})\allowbreak{}c1ccc(Cl)\allowbreak{}cc1 & 4-Cl-nitrobenzene & held-out & 49.734 \\
O={[}N+{]}\allowbreak{}({[}O-{]}\allowbreak{})\allowbreak{}c1ccccc1 & Nitrobenzene & held-out & 54.522 \\
Cl & C2: alkylation & tabulated & \ensuremath{-}92.31 \\
O & all six nitroarene reductions; C1: reductive amination & tabulated & \ensuremath{-}241.826 \\
{[}H{]}\allowbreak{}{[}H{]} & all six nitroarene reductions; C1: reductive amination & tabulated & 0 \\
\end{longtable}
}
}
\end{landscape}

\section*{S4. Compiled Reference Enthalpies of Vaporization for the Process Solvents}\label{s4.-compiled-reference-enthalpies-of-vaporization-for-the-process-solvents}

\begin{landscape}
{\scriptsize
\needspace{8\baselineskip}\textbf{Table S4. Compiled reference enthalpies of vaporization, with sources, methods and verification status. Values at 298.15 K are listed where established; unconfirmed temperatures are identified in the notes. Source-reported uncertainties are retained. These values provide reference context for the process solvents and are not used to calculate the main-text prediction-accuracy metrics.}

{\def\LTcaptype{none} 
\begin{longtable}[]{@{}
  >{\raggedright\arraybackslash}p{(\linewidth - 8\tabcolsep) * \real{0.2166}}
  >{\raggedright\arraybackslash}p{(\linewidth - 8\tabcolsep) * \real{0.1454}}
  >{\raggedright\arraybackslash}p{(\linewidth - 8\tabcolsep) * \real{0.2167}}
  >{\raggedright\arraybackslash}p{(\linewidth - 8\tabcolsep) * \real{0.1928}}
  >{\raggedright\arraybackslash}p{(\linewidth - 8\tabcolsep) * \real{0.2285}}@{}}
\toprule\noalign{}
\begin{minipage}[b]{\linewidth}\raggedright
\textbf{Solvent}
\end{minipage} & \begin{minipage}[b]{\linewidth}\raggedright
\textbf{\ensuremath{\Delta}vapH, 298.15 K (kJ/mol)}
\end{minipage} & \begin{minipage}[b]{\linewidth}\raggedright
\textbf{Method class}
\end{minipage} & \begin{minipage}[b]{\linewidth}\raggedright
\textbf{Source read}
\end{minipage} & \begin{minipage}[b]{\linewidth}\raggedright
\textbf{Status / note}
\end{minipage} \\
\midrule\noalign{}
\endhead
\bottomrule\noalign{}
\endlastfoot
DMF & 46.9 (u not reported) & not confirmed & NIST WebBook entry citing Barone et al. 1985 & temperature of the reported value not stated \\
Dichloromethane & 29.03 \ensuremath{\pm} 0.08 & direct (evaluated calorimetry) & NIST WebBook entry citing Manion 2002 & 298.15 K basis listed as standard conditions; not confirmed in the original \\
2-MeTHF & -- & -- & -- & no 298.15 K value obtained; a vapour-pressure-derived value (Lepori et al. 2017) was not read \\
GVL & 53.9 \ensuremath{\pm} 0.2 & vapour-pressure derived (transpiration, 276--350 K) & NIST WebBook entry citing Emel\textquotesingle yanenko et al. 2008/2009 & reported at 298.15 K per a secondary source; primary not read \\
Ethyl acetate & 35.6 (u not reported) & correlation evaluated at 298.15 K (this work) & Majer--Svoboda correlation printed in NIST WebBook (stated range 298--363 K) & our evaluation of a published correlation \\
NMP & 54.88 \ensuremath{\pm} 0.13 & vapour-pressure derived & NIST WebBook entry citing Steele et al. 1990 & temperature of the reported value not listed \\
CPME & -- & -- & -- & no published value located \\
Cyrene & 61.6 \ensuremath{\pm} 0.4 & vapour-pressure derived (transpiration, 279--335 K) & Andreeva et al. 2021 (value read in the first author\textquotesingle s thesis) & uncertainty definition not recorded \\
\end{longtable}
}
}
\end{landscape}

\section*{S5. Parity Plots for the Remaining Property Models}\label{s5.-parity-plots-for-the-remaining-property-models}

\begin{figure}[htbp]
\centering
\includegraphics[width=2.94in]{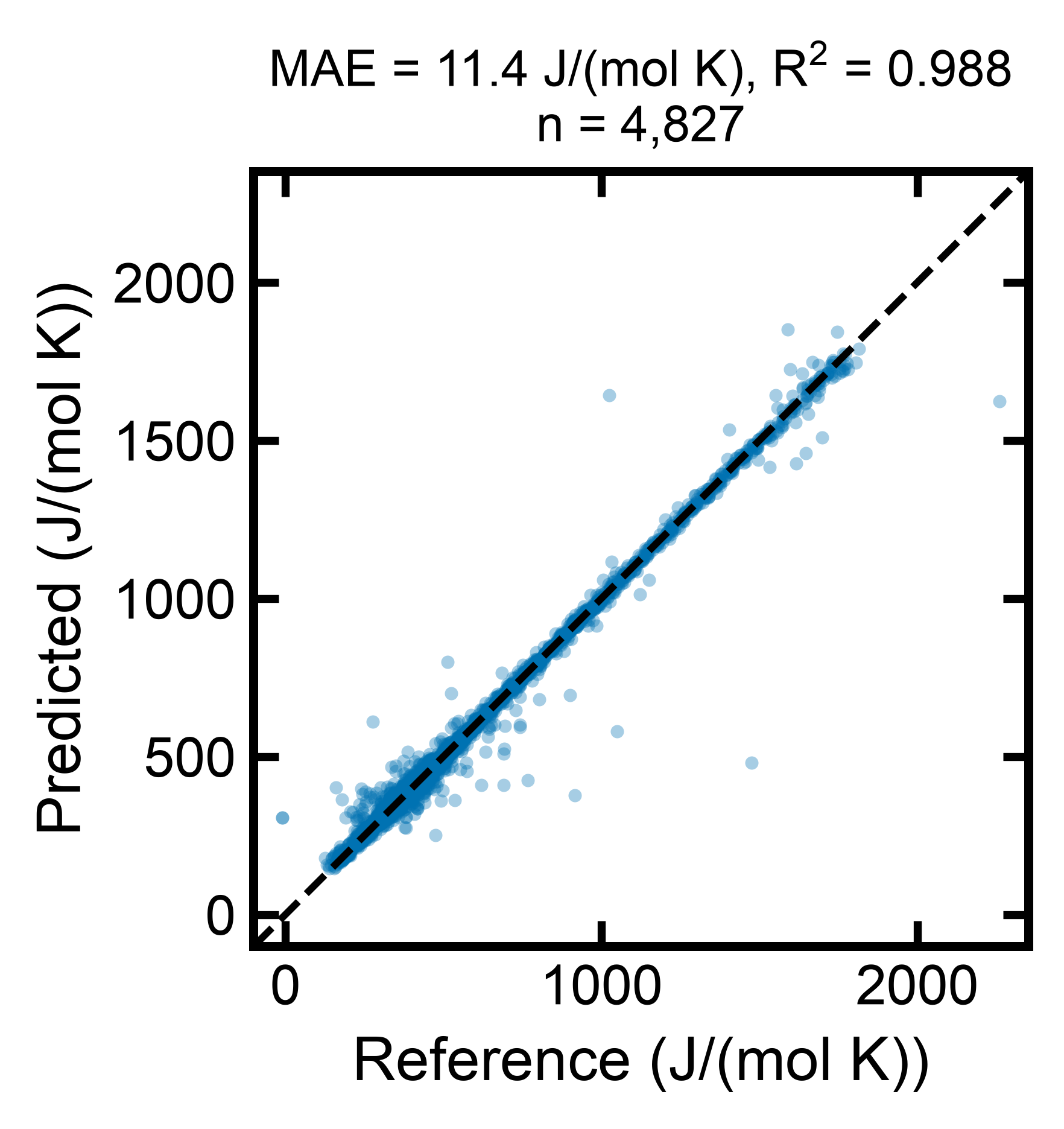}
\caption{\textbf{Figure S1.} Grouped out-of-fold predicted versus reference values for S\ensuremath{^{\circ}} (g, 298.15 K) (n = 4,827). MAE and R\ensuremath{^{2}}: means over folds; dashed line: parity.}
\end{figure}

\begin{figure}[htbp]
\centering
\includegraphics[width=2.86in]{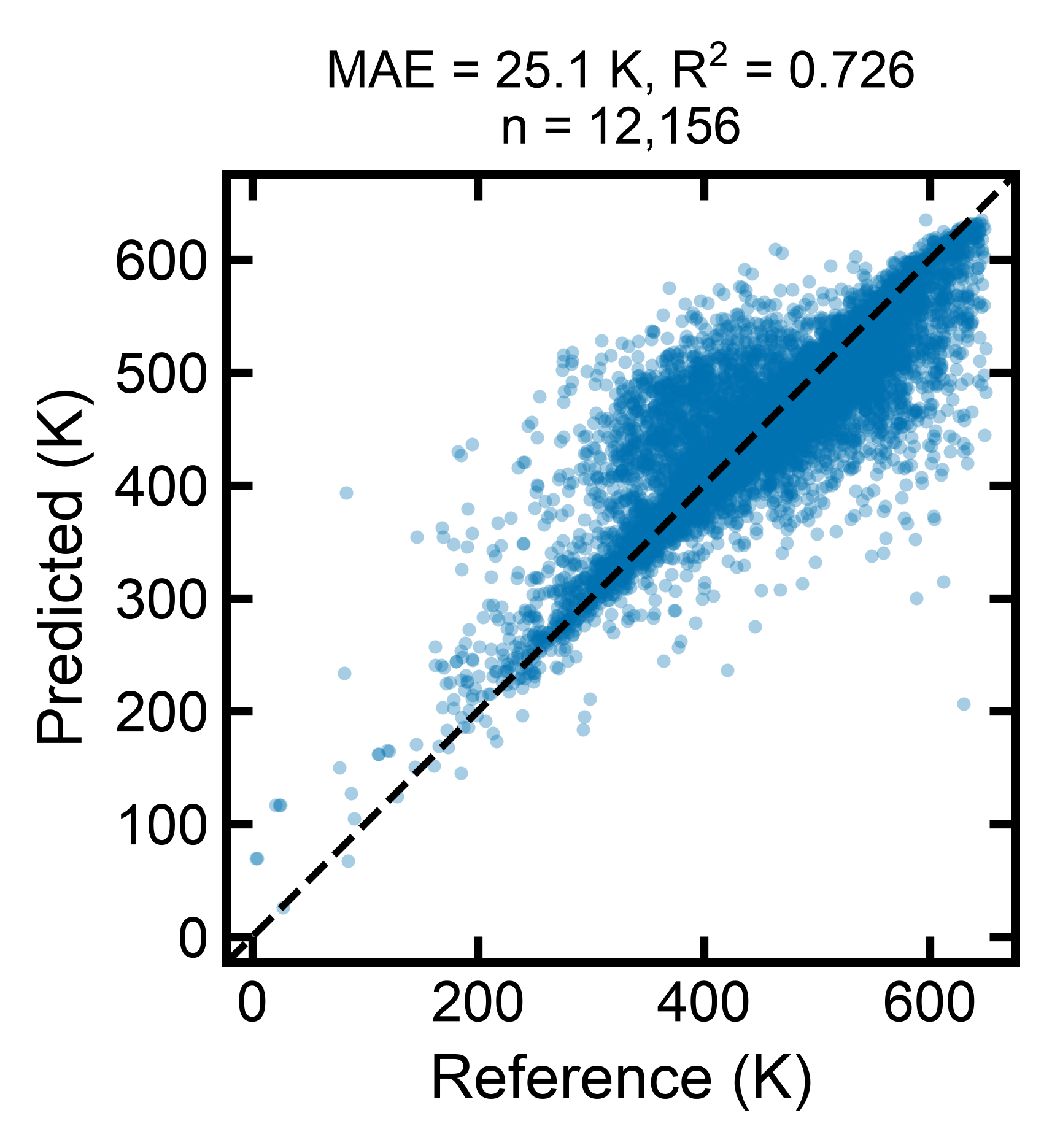}
\caption{\textbf{Figure S2.} Grouped out-of-fold predicted versus reference values for Tb (n = 12,156). MAE and R\ensuremath{^{2}}: means over folds; dashed line: parity.}
\end{figure}

\begin{figure}[htbp]
\centering
\includegraphics[width=2.86in]{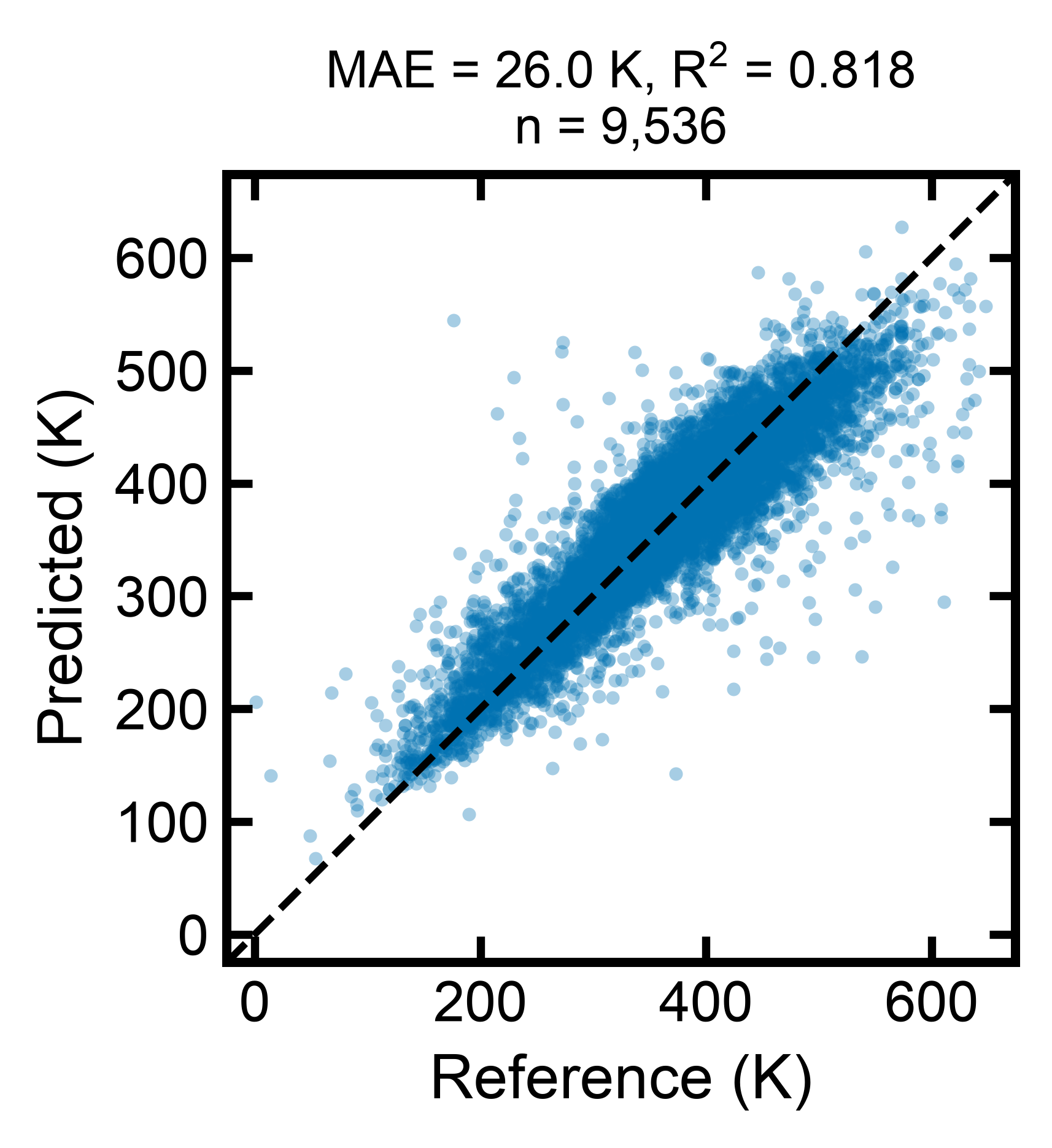}
\caption{\textbf{Figure S3.} Grouped out-of-fold predicted versus reference values for Tm (n = 9,536). MAE and R\ensuremath{^{2}}: means over folds; dashed line: parity.}
\end{figure}

\begin{figure}[htbp]
\centering
\includegraphics[width=2.86in]{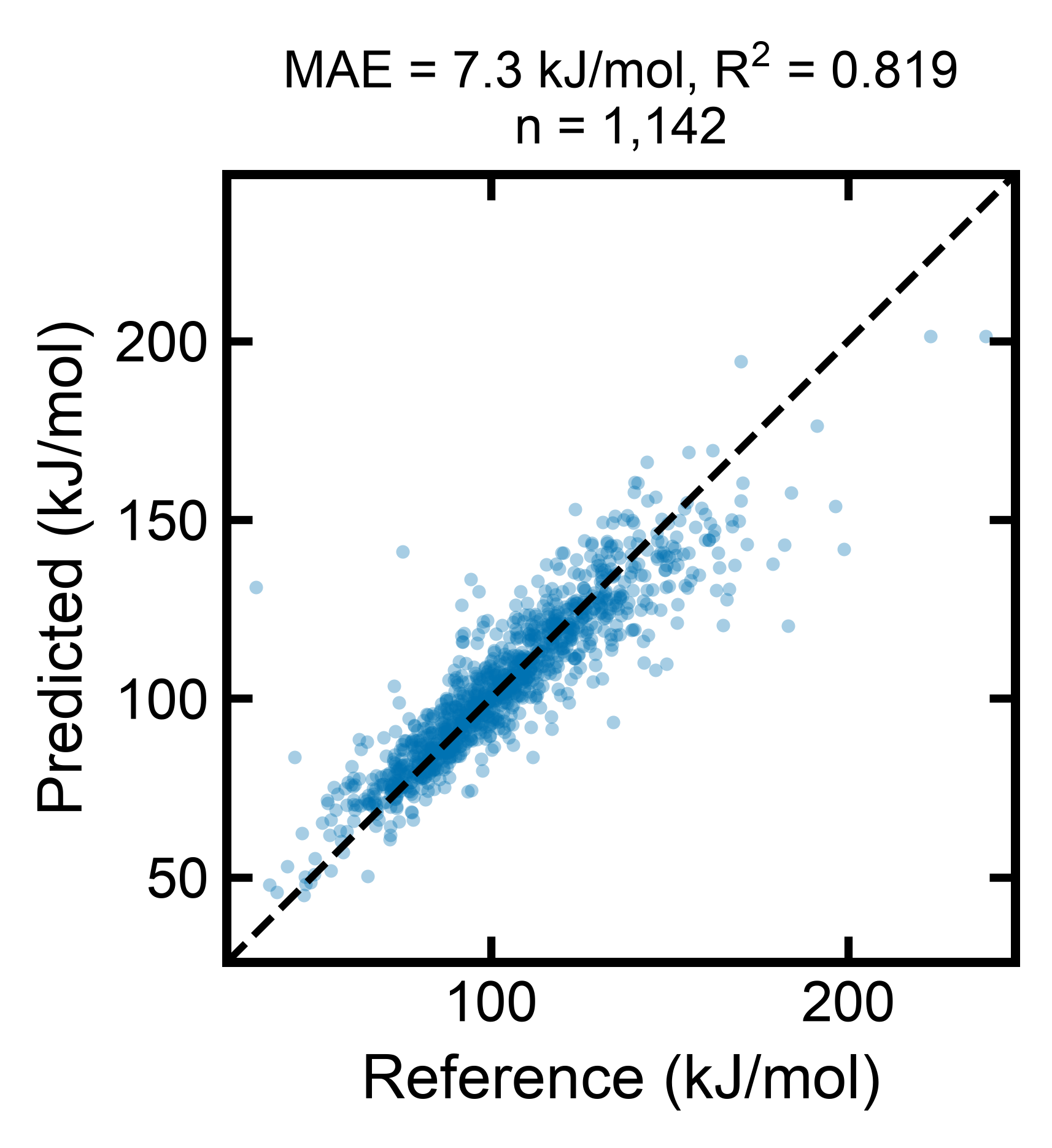}
\caption{\textbf{Figure S4.} Grouped out-of-fold predicted versus reference values for \ensuremath{\Delta}Hsub (298 K) (n = 1,142). MAE and R\ensuremath{^{2}}: means over folds; dashed line: parity.}
\end{figure}

\begin{figure}[htbp]
\centering
\includegraphics[width=2.86in]{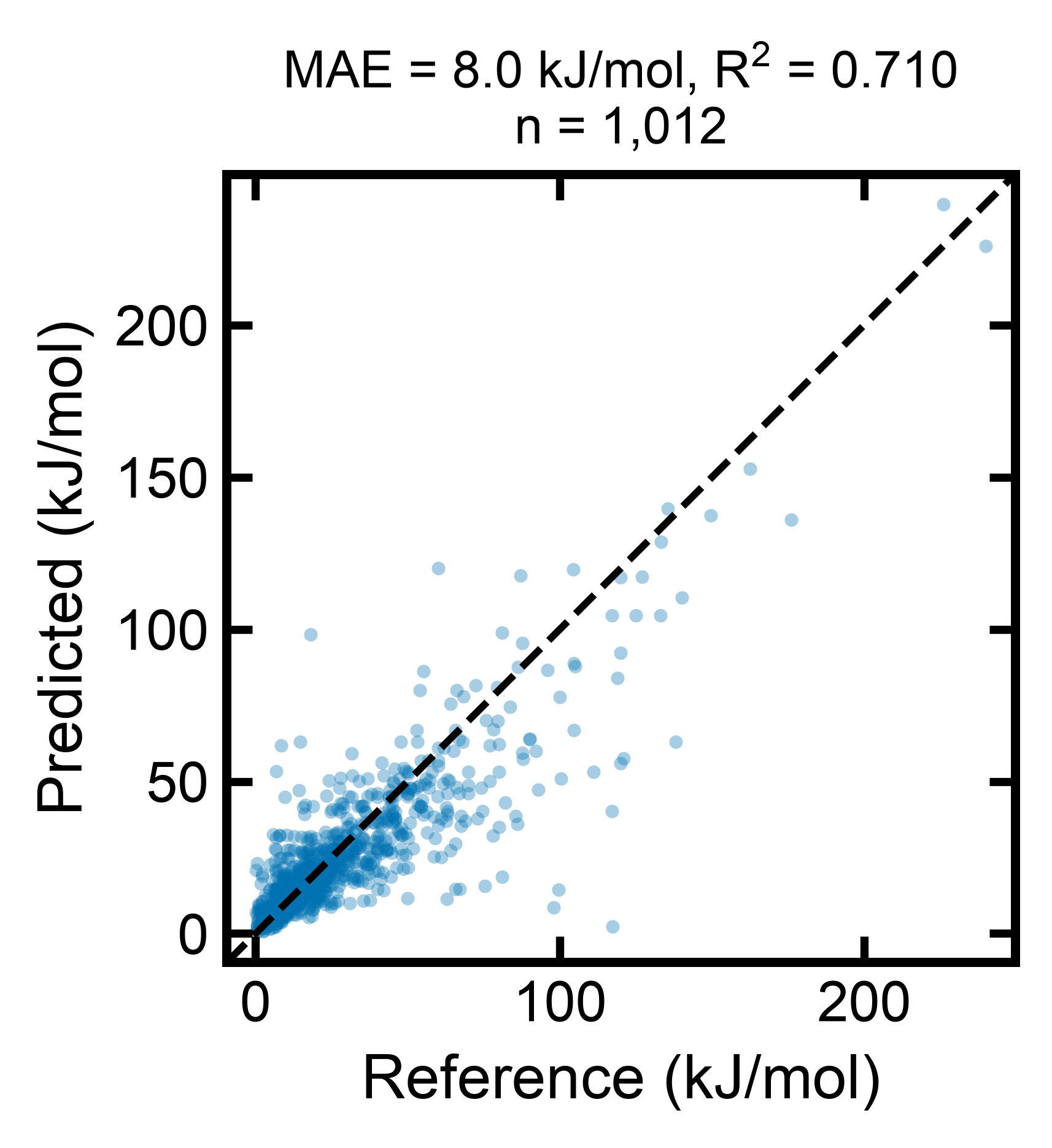}
\caption{\textbf{Figure S5.} Grouped out-of-fold predicted versus reference values for \ensuremath{\Delta}Hfus (Tm) (n = 1,012). MAE and R\ensuremath{^{2}}: means over folds; dashed line: parity.}
\end{figure}

\end{document}